\documentclass[12pt]{article}
\usepackage{amsfonts,amsmath,amssymb,epsf, framed}
\usepackage{amsmath,braket}
\usepackage{graphicx,hyperref, color}
\usepackage{cite}
\usepackage{comment}
\usepackage{dsfont} 
\usepackage{bm} 
\usepackage{booktabs} 
\usepackage{subfigure}

\edef\restoreparindent{\parindent=\the\parindent\relax}
\usepackage{parskip}
\restoreparindent

\hypersetup{
    bookmarks=true,         
    unicode=false,          
    pdftoolbar=true,        
    pdfmenubar=true,        
    linktocpage=true,       
    pdffitwindow=false,     
    pdfstartview={FitH},    
    pdfnewwindow=true,      
    colorlinks=true,       
    linkcolor=blue,          
    citecolor=blue,        
    filecolor=blue,      
    urlcolor=blue           
}
\numberwithin{equation}{section}									

\newcommand{\sgn}{\textrm{sgn}}
\newcommand{\la}{\langle}
\newcommand{\ra}{\rangle}
\newcommand{\Tr}{\textrm{Tr}}
\newcommand{\eff}{\textrm{eff}}
\newcommand{\act}{\textrm{act}}	
\newcommand{\tot}{\textrm{tot}}

\newcommand{\onshell}{\scriptsize\mbox{on-shell}}

\let\a=\alpha \let\b=\beta \let\c=\chi \let\d=\delta   \let\g=\gamma   \let\l=\lambda \let\m=\mu 
  \let\r=\rho \let\s=\sigma \let\t=\tau \let\th=\theta   \let\x=\xi  
 \let\D=\Delta     \let\S=\Sigma    
\def\nn{\nonumber}
\def\inf{\infty}

\def\pa{\partial}

\def\ol{\overline}
\def\wtd{\widetilde}

\begin{document}

\begin{titlepage}
\thispagestyle{empty}

\vspace*{-1.5cm}
\begin{flushright}
OU-HET-1340 \\
RIKEN-iTHEMS-Report-26\\
\vspace*{1.5cm}
\end{flushright}

\begin{center}
\noindent{ \Large \textbf{Wormholes and Large N Averaging of SYK}}\\
\vspace{1.5cm}

\quad Kanato Goto$^{a,b}$, \, Kenta Suzuki$^c$ \ and \ Tomonori Ugajin$^{d}$
\vspace{1cm}\\

{\it ${}^a$Department of Physics, The University of Osaka, \\[2pt] Machikaneyama-Cho 1-1, Toyonaka 560-0043, Japan}, \\[8pt]
{\it ${}^b$ RIKEN Center for Interdisciplinary Theoretical and Mathematical Sciences (iTHEMS), RIKEN, 
2-1 Hirosawa, Wako, Saitama 351-0198, Japan} \\[8pt]
{\it ${}^c$Graduate School of Arts and Sciences, University of Tokyo, \\[2pt] Komaba, Meguro-ku, Tokyo 153-8902, Japan}, \\[8pt]
{\it ${}^d$Department of Physics, Rikkyo University, Toshima, Tokyo 171-8501, Japan}

\vskip 5em
\end{center}
\begin{abstract}
We investigate whether averaging over the number of fermions $N$, rather than over random couplings, can reproduce wormhole-like contributions in the Sachdev-Ye-Kitaev (SYK) model. Building on the partially disorder-averaged SYK model, whose effective action admits both wormhole and half-wormhole saddles, we study how these contributions are modified by Gaussian averaging over $N$ while keeping the microscopic couplings fixed.

To follow the individual saddle contributions explicitly, we use the
zero-dimensional SYK model. In the fixed-coupling limit, the
half-wormhole sector reproduces factorization at each fixed $N$,
yet contributes to the connected two-boundary amplitude when the
two boundaries are averaged over a common $N$. It is in this sense
that the half-wormhole sector acquires a wormhole-like character.
We then examine the spectral consequences of averaging over $N$
in the ordinary time-independent SYK model.
Although the spectral form factor at fixed $N$ and fixed couplings exhibits erratic oscillations, averaging over a family of theories with different $N$ reveals a smoother dip–ramp–plateau structure. We also examine the dependence of this behavior on the choice of time normalization, comparing the alignment of dip and Heisenberg times.

Our results suggest that averaging over $N$ can suppress microscopic spectral fluctuations and reveal wormhole-like features without performing a conventional disorder average over the couplings.

\end{abstract}

\end{titlepage}

\newpage

\tableofcontents

\section{Introduction}
\label{sec:introduction}
In large-$N$ theories that admit holographic duals \cite{Maldacena:1997re,Gubser:1998bc,Witten:1998qj}, physical observables can exhibit rapid and erratic oscillations as functions of $N$ or time \cite{Cotler:2016fpe}. A representative example is the spectral form factor, whose intricate time dependence reflects the discreteness of the microscopic energy spectrum \cite{prange1997spectral}. By contrast, observables computed from the path integral of the dual semiclassical gravitational theory generally display smooth behavior. Understanding this apparent discrepancy between the microscopic fluctuations of the boundary theory and the smooth behavior predicted by semiclassical gravity is an important problem in holography \cite{Maldacena:2001kr}.

The relation between low-dimensional gravity and ensembles of boundary theories provides an important clue to this problem. A representative example is two-dimensional Jackiw--Teitelboim (JT) gravity \cite{Jackiw:1984je,Teitelboim:1983ux}. JT gravity describes the low-energy regime of near-extremal black holes, and its low-energy boundary dynamics is governed by the Schwarzian effective action \cite{Almheiri:2014cka,Jensen:2016pah,Maldacena:2016upp,Engelsoy:2016xyb}. The Sachdev--Ye--Kitaev (SYK) model \cite{Sachdev:1992fk,Kitaev:2015}, a fermionic system with random all-to-all interactions, is likewise described by the Schwarzian effective action in its large-$N$ and low-energy limit \cite{Polchinski:2016xgd,Maldacena:2016hyu,Jevicki:2016ito,Mertens:2017mtv,Kitaev:2017awl}. For this reason, the SYK model has been extensively studied as a microscopic model for understanding the boundary dynamics of JT gravity. In the conventional treatment of SYK, the coupling constants specifying the fermionic interactions are introduced as random variables, and an ensemble average over these couplings is performed. This averaging procedure allows the theory to be reformulated in terms of an effective action for bilocal fields $G$ and $\Sigma$, making its connection to semiclassical gravity more transparent.

Furthermore, when the JT gravity path integral includes contributions from different spacetime topologies, including wormholes connecting multiple boundaries, the resulting expansion can be described by a random-matrix integral. In particular, wormholes connecting distinct boundaries correspond to connected correlation functions of partition functions in the random-matrix ensemble. This correspondence shows that the JT gravity path integral computes quantities averaged over an ensemble of boundary Hamiltonians, rather than observables associated with a single fixed quantum-mechanical system \cite{Saad:2019lba}.

These results suggest that some form of averaging over boundary theories plays an important role in understanding the smooth observables appearing in semiclassical gravity \cite{Coleman:1988cy,Giddings:1988cx,Maldacena:2004rf}. Ensemble averaging over coupling constants in SYK and the random-matrix ensemble associated with JT gravity are concrete realizations of this idea. In general holographic theories, however, the microscopic coupling constants defining the boundary theory are fixed, and a natural ensemble over such couplings need not exist. This raises the question of whether averaging over coupling constants is essential for obtaining the smooth observables described by semiclassical gravity, or whether a different averaging procedure can reproduce similar physics \cite{Blommaert:2019wfy,Schlenker:2022dyo,Cotler:2022rud}.

In this context, Kudler-Flam and Witten \cite{Kudler-Flam:2026nzz} have recently discussed a prescription of Mellin averaging in which the parameter $N$ itself is subject to averaging in a large-$N$ theory. The aim is to remove contributions that oscillate rapidly as functions of $N$ and thereby extract a smooth component associated with the semiclassical gravitational description. Their proposal suggests the possibility of reproducing physics characteristic of wormholes through averaging over $N$, without performing an ensemble average over microscopic coupling constants. A similar but different large-$N$ filtering is also proposed by H.~Liu in \cite{Liu:2025ikq,Liu:2026fnd}.

Motivated by Mellin averaging and large-$N$ filtering, in this work, we investigate this question concretely in the SYK model with a simple Gaussian average over the sizes $N$ of a fixed-coupling SYK family.
Our goal is to determine whether correlations associated with wormholes can arise from averaging over the number $N$ of fermions while keeping a single microscopic coupling configuration fixed. More specifically, we construct SYK models with different values of $N$ from a common coupling tensor and average their observables over $N$. Rather than generating an independent set of couplings whenever $N$ is changed, we consider a family of theories constructed from one fixed microscopic realization. In this way, we aim to isolate the effects of $N$-averaging without invoking the conventional coupling-ensemble average.

An important clue to this problem comes from our previous analysis of an SYK model with partially fixed couplings \cite{Goto:2021wfs}. In that model, the effective action contains, in addition to the usual bilocal fields $G$ and $\Sigma$ of SYK, local fields $G^{\sigma}$ and $\Sigma^{\sigma}$ associated with the fixed couplings. For the two-boundary partition function, the effective action is expressed in terms of bilocal fields $G_{LR}$ and $\Sigma_{LR}$ connecting the left and right boundaries, together with fields $G^{\sigma}_a$ and $\Sigma^{\sigma}_a$, where $a=L, R$, associated with each individual boundary. The saddle-point configurations of this action include wormhole-type configurations connecting the two boundaries and half-wormhole-type configurations that extend from an individual boundary and terminate in the bulk interior.

From the viewpoint of the spectral form factor, the wormhole contribution produces a smooth ramp, whereas the half-wormhole sector is expected to be associated with the erratic oscillations that appear in the fixed-coupling theory \cite{Saad:2018bqo,Saad:2021rcu,Mukhametzhanov:2021nea,Garcia-Garcia:2021squ,Saad:2021uzi,Blommaert:2021fob,Peng:2022pfa}. It is therefore conceivable that, when one averages over $N$ while keeping the couplings fixed, the contributions of the half-wormhole sector are reorganized, and part of this sector appears as wormhole-like correlations between the left and right boundaries. In this work, we examine this picture of a partial reorganization of half-wormhole contributions into wormhole-like contributions.

We first study this mechanism in the zero-dimensional SYK model through a saddle-point analysis of the effective action. Introducing a Gaussian average over $N$ modifies the weights of the original saddle-point contributions in a manner that depends on their on-shell actions. 

At fixed $N$, the half-wormhole sector reproduces the product of the
two one-boundary amplitudes. After averaging over a common $N$, its
contribution differs from the product of the separately averaged
amplitudes.
This result supports the picture that $N$-averaging reorganizes half-wormhole contributions into wormhole-like two-boundary correlations.

We next investigate the spectral consequences of this picture numerically in the ordinary, time-independent SYK model. At each fixed value of $N$ and for a fixed coupling realization, the spectral form factor exhibits large, erratic oscillations in time. When we instead average over several system sizes constructed from the same coupling tensor, some of these oscillations are suppressed and the overall dip--ramp--plateau structure becomes more apparent. This observation suggests that averaging over $N$ can suppress irregular components of the microscopic fixed-coupling spectrum and reveal universal structures characteristic of random-matrix theory \cite{Altland:2017eao}.

Care is required, however, when averaging spectral form factors across different values of $N$, because the normalization of time is not unique. In general, the dip time and the Heisenberg time characterizing the crossover from the ramp to the plateau have different dependences on $N$. Comparing observables at different $N$ therefore requires a prescription for identifying the corresponding times. We compare, in particular, averages in which the dip times are aligned with averages in which the Heisenberg times are aligned, and examine the extent to which the resulting observables depend on this choice. Our exploratory numerical calculations indicate that aligning the Heisenberg times produces a better overlap of the curves in the late ramp--plateau regime, whereas the suppression of erratic oscillations by averaging is of comparable magnitude for the two prescriptions.

Finally, we discuss the physical meaning of $N$-averaging from the viewpoint of ensembles of boundary theories in topological gravity. In topological gravity models of the Marolf--Maxfield type \cite{Marolf:2020xie}, the dimension of the boundary Hilbert space itself becomes an ensemble variable. In these models, the Hilbert-space dimension follows a Poisson-type probability distribution, which can be approximated by a Gaussian near its peak when its mean is large. This structure illustrates the naturalness of treating the size of a boundary theory as a random variable. In the SYK model, the Hilbert-space dimension is determined by the number $N$ of fermions through $D=2^{N/2}$. Thus, averaging over Hilbert-space dimension and averaging over $N$ are closely related, although the corresponding probability distributions are not generally identical. From this perspective, the ensemble structure of topological gravity provides a conceptual motivation for considering Gaussian $N$-averaging.

Through these analyses, we aim to clarify how averaging over $N$ in a family of SYK theories with fixed microscopic couplings reorganizes contributions from the half-wormhole sector and how this reorganization is related to wormhole-like two-boundary correlations and smooth spectral structures. In particular, by combining analytic results in the zero-dimensional model with numerical calculations of the spectral form factor in ordinary SYK, we investigate the role of $N$-averaging as an alternative to averaging over an ensemble of couplings.

\section{From disorder averaging to $N$ averaging}
\label{sec:from-disorder-to-N}

Before introducing our average over the number of fermions, we first review
what is averaged in the conventional SYK model and why this averaging is
closely related to the appearance of wormhole-type correlations.  This will
make the question studied in this paper precise without assuming any of the
specific constructions introduced in later sections.

\subsection{The conventional SYK model}
\label{sec:ordinary-SYK-review}

The SYK model consists of $N$ Majorana fermions $\chi_i$, $i=1,\ldots,N$,
satisfying
\begin{align}
\{\chi_i,\chi_j\}
&=
\delta_{ij},
\end{align}
with a $q$-body Hamiltonian
\begin{align}
H_N[J]
&=
\frac{i^{q/2}}{q!}
\sum_{i_1,\ldots,i_q=1}^{N}
J_{i_1\cdots i_q}\,
\chi_{i_1}\cdots\chi_{i_q}.
\label{eq:ordinary-SYK-H}
\end{align}
The coupling tensor $J_{i_1\cdots i_q}$ is totally antisymmetric.  In the
usual SYK ensemble, its independent components are Gaussian random variables
with
\begin{align}
\big\la J_{i_1\cdots i_q}\big\ra_J
&=
0,
\end{align}
and
\begin{align}
\big\la
J_{i_1\cdots i_q}J_{j_1\cdots j_q}
\big\ra_J
&=
\frac{(q-1)!J^2}{N^{q-1}}
\delta_{i_1\cdots i_q,j_1\cdots j_q},
\label{eq:ordinary-SYK-random-couplings}
\end{align}
where the delta symbol on the right-hand side denotes the identity on the
space of antisymmetric $q$-index tensors.  For one fixed realization of
$J_{i_1\cdots i_q}$, Eq.~\eqref{eq:ordinary-SYK-H} defines an ordinary quantum
system with a definite Hamiltonian and a definite spectrum.  Its partition
function is
\begin{align}
Z_N(\beta;J)
&=
\Tr_{\mathcal H_N}
e^{-\beta H_N[J]}.
\label{eq:ordinary-SYK-partition-function}
\end{align}
Thus randomness is not required in order to define an individual SYK
Hamiltonian.  It enters when we decide to average observables over the
ensemble of couplings.

For example, the conventional disorder average of an observable
$\mathcal O_N[J]$ is
\begin{align}
\big\la \mathcal O_N\big\ra_J
&=
\int dJ\,P_N[J]\,\mathcal O_N[J],
\label{eq:ordinary-SYK-J-average}
\end{align}
where $P_N[J]$ is the Gaussian probability distribution specified by
Eq.~\eqref{eq:ordinary-SYK-random-couplings}. 
The role of the disorder average is especially transparent for observables
involving two copies of the theory.  Consider
\begin{align}
\big\la
Z_N(\beta_L;J)Z_N(\beta_R;J)
\big\ra_J
&=
\int dJ\,P_N[J]\,
Z_N(\beta_L;J)Z_N(\beta_R;J).
\label{eq:ordinary-SYK-two-copy-average}
\end{align}
The same random couplings $J$ appear in the two factors before the average is
taken.  Consequently, the average of the product is not in general equal to
the product of the averages,
\begin{align}
\big\la Z_LZ_R\big\ra_J
&\neq
\big\la Z_L\big\ra_J
\big\la Z_R\big\ra_J.
\label{eq:ordinary-SYK-nonfactorization}
\end{align}

This structure has a useful large-$N$ description.  For two copies
$a,b=L,R$, one introduces
\begin{align}
G_{ab}(\tau_1,\tau_2)
&=
\frac{1}{N}
\sum_{i=1}^{N}
\chi_i^a(\tau_1)\chi_i^b(\tau_2).
\label{eq:ordinary-SYK-two-copy-G}
\end{align}
After the disorder average, the effective action contains not only the
one-copy fields $G_{LL}$ and $G_{RR}$ but also the fields $G_{LR}$ and
$G_{RL}$ that directly relate the two copies.  Saddle points with nonzero
off-diagonal fields give connected contributions to two-copy observables.
In the SYK/JT-gravity correspondence, such connected saddles are interpreted
as the boundary description of geometries in which the two asymptotic
boundaries are connected by a wormhole
\cite{Saad:2018bqo,Saad:2019lba}.

The point relevant for this paper is therefore not simply that the SYK
couplings are random.  Rather, the disorder average is taken over variables
that are shared by the two copies.  This common averaging can generate a
connected two-copy contribution even when the two copies are otherwise
independent.  In the conventional SYK model the shared variables are the
random couplings $J_{i_1\cdots i_q}$.  In the large-$N$ collective
description, the connected contribution can be represented by saddle points
with nonzero replica-off-diagonal fields and is then related, in the SYK/JT
dictionary, to wormhole-type geometries.

\subsection{Replacing the coupling average by an average over $N$}
\label{sec:basic-question-N-average}

The basic question of this paper is whether the averaging variable can be
changed.  In the conventional SYK treatment, the fermion number $N$ is held
fixed and observables are averaged over the random couplings $J$.  Here we ask
what happens if this logic is reversed: we do not perform the conventional
ensemble average over independent coupling realizations, and instead average
observables over different values of the fermion number $N$ while retaining
common microscopic coupling information across the family of theories.

This replacement is not automatic.  A theory with $N_1$ fermions and a theory
with $N_2$ fermions do not contain exactly the same set of coupling
components.  Therefore, before carrying out the $N$ average, one must specify
how the microscopic theories at different $N$ are related.  We postpone that
microscopic specification to the later sections.  At the present stage, it is
enough to regard them as a prescribed family of SYK theories whose coupling
data are correlated across different values of $N$, rather than independently
redrawn for every $N$.

Once such a family has been specified, an $N$-averaged observable has the form
\begin{align}
\big\la \mathcal O_N\big\ra_N
&=
\sum_{N\in\mathcal N}p_N\,\mathcal O_N,
\label{eq:basic-discrete-N-average}
\end{align}
where $p_N$ is a probability distribution over the allowed values of $N$.
The continuous Gaussian distribution used in this paper will be introduced in
Sec.~\ref{sec:average} as the large-$N$ approximation to this idea.

The analogy with disorder averaging is already visible for a two-copy
quantity.  If both copies are evaluated at the same value of $N$, then
\begin{align}
\big\la Z_L Z_R\big\ra_N
&=
\sum_{N\in\mathcal N}
p_N\,Z_L(N)Z_R(N),
\label{eq:basic-two-copy-N-average}
\end{align}
which need not agree with the quantity $\big\la Z_L\big\ra_N
\big\la Z_R\big\ra_N$. 
This is a purely algebraic observation, and by itself it does not imply the
existence of a gravitational wormhole.  The dynamical question addressed in
this paper is whether this $N$-induced correlation is reflected in the
large-$N$ saddle structure of SYK in a way analogous to the connected
contributions generated by the conventional disorder average.

There is also an important conceptual difference between the two averages.
For fixed $N$, varying $J$ changes the Hamiltonian while leaving the number of
fermions and the microscopic Hilbert-space dimension unchanged.  By contrast,
varying $N$ can change the number of microscopic degrees of freedom itself;
for even $N$, the full Majorana Hilbert space has dimension
\begin{align}
\dim\mathcal H_N
&=
2^{N/2}.
\label{eq:basic-SYK-Hilbert-dimension}
\end{align}
Thus an average over $N$ requires an additional prescription for relating
quantum systems of different sizes.  This issue will be treated separately
after we define the Gaussian $N$ average in the next subsection.  The purpose of
the present section is only to isolate the central question: whether the
correlations conventionally exposed by averaging over random couplings can
instead be reproduced, or partially reproduced, by averaging over the number
of fermions while retaining fixed microscopic coupling information.

\subsection{Average over $N$}
\label{sec:average}
Let us now introduce a probability distribution for $N$ by
	\begin{align}
		P_\m(N;\ol{N}) \, = \, \frac{1}{\sqrt{2\pi \m^2}} \exp \left[ - \frac{(N- \ol{N})^2}{2\m^2} \right] \, .
	\label{eq:P(N)}
    \end{align}
With this Gaussian distribution, we define averaging over $N$ by
	\begin{align}
		\big\la X(N) \big\ra_N \, := \, \int_{-\inf}^\inf dN \, P_\m(N;\ol{N}) \, X(N) \, ,
	\label{eq:F_N}
	\end{align}
for an arbitrary function $X(N)$. Of course, this continuous distribution is not exactly correct, since $N$ is a positive integer.
However, in Appendix~\ref{app:discrete} we show that a more appropriate discrete distribution can be approximated by this continuous distribution in the large $\ol{N}$ limit up to exponentially small corrections.
Another discussion on averages over theories with discrete random variables can be found in \cite{Peng:2020rno}.
If we assume this continuous distribution, then we have 
	\begin{align}
		\big\la 1 \big\ra_N \, = \, 1 \, , \qquad \big\la N \big\ra_N \, = \, \ol{N} \, , \qquad \big\la N^2 \big\ra_N \, = \, \ol{N}^2 + \m^2 \, , \qquad \big\la e^{-N S} \big\ra_N \, = \, e^{- \ol{N} S + \frac{\m^2}{2} S^2} \, ,
	\label{eq:F(e^{-NS})}
	\end{align}
where we assumed that $S$ is independent of $N$.
From the last equation, we can see that when $\m$ is small, the large $\ol{N}$ saddles are identical to the large $N$ saddles. 
Therefore, to search for a possibility of new saddles, in the following we consider $\m = \sqrt{\ol{N}} \m_0$ with $\m_0 = \mathcal{O}(\ol{N}^0)$. Also for convenience, we restrict $\m_0\ge 0$ without loss of generality.
The last equation should be used with some care when the Gaussian integral over the whole real line is regarded as an approximation to an average over physical positive values of $N$.
For real $S$, the insertion $e^{-NS}$ shifts the center of the Gaussian from $\bar N$ to
\begin{align}
N_{\rm sp}
&=
\bar N-\mu^2 S.
\label{eq:N-sp-general}
\end{align}
Therefore, it is not sufficient to require only that the original Gaussian distribution is sharply peaked around a large $\bar N$.
The shifted saddle should also remain well inside the physical large-$N$ region. In particular, for a positive integer $N$, we require parametrically
\begin{align}
\mu\gg 1,\qquad N_{\rm sp}
&\gg
\mu,
\qquad
N_{\rm sp}
\gg
1.
\label{eq:N-sp-condition}
\end{align}

If the allowed range of $N$ also has an upper endpoint $N^*$, as in Model 2 below, we similarly require
\begin{align}
N^*-N_{\rm sp}
&\gg
\mu,
\qquad
N^*-N_{\rm sp}
\gg
1.
\end{align}
If one of these conditions fails, the unrestricted Gaussian integral may be dominated by an endpoint or even by an unphysical region, and the corresponding endpoint contribution should be analyzed separately.

\subsection{Two realizations of the $N$ average}
\label{sec:why-two-models}

The averaging prescription introduced in Sec.~\ref{sec:average} is simple at the level of numerical observables. Once a family of quantities $X(N)$ is specified, one may define
\begin{align}
\big\la X(N) \big\ra_N
&=
\int dN\,P_\m(N;\ol N)\,X(N).
\end{align}
However, applying this prescription to a quantum many-body system raises an additional question. What precisely is meant by changing $N$ from one member of the family to another?

For the SYK model, $N$ is not merely a continuous parameter appearing in the action. It counts the number of Majorana fermions and therefore determines the size of the microscopic quantum system. For even $N$, the Hilbert-space dimension is
\begin{align}
\dim \mathcal H_N
&=
2^{N/2}.
\label{eq:hilbert-dim-N}
\end{align}
Consequently, if we change the total number of fermions from $N_1$ to $N_2$, we generally move from one Hilbert space $\mathcal H_{N_1}$ to another Hilbert space $\mathcal H_{N_2}$. This is qualitatively different from the usual disorder average at fixed $N$, where all Hamiltonians act on the same Hilbert space and only the couplings are varied.

This distinction matters for the interpretation of the $N$ average. At the level of partition functions, one can certainly average numbers obtained from theories of different sizes. But if one wants to understand the average as an operation on a family of quantum theories, or to compare it with sector averages that appear in gravitational discussions, one must specify how the theories at different $N$ are related. In particular, one should distinguish between two logically different possibilities: changing the total number of microscopic fermions, or keeping the total microscopic system fixed while changing only which part of it carries the $N$-dependent structure.

We therefore study two realizations of the $N$ average.

\paragraph{Model 1: varying the total number of fermions}
\label{sec:model1-motivation}

In the first realization, which we call Model 1, $N$ is the total number of Majorana fermions in the SYK model. For each value of $N$, we consider a Hamiltonian of the form
\begin{align}
H_N
&=
\frac{i^{q/2}}{q!}
\sum_{i_1,\ldots,i_q=1}^{N}
J^{(N)}_{i_1\cdots i_q}
\chi_{i_1}\cdots\chi_{i_q},
\qquad
\{\chi_i,\chi_j\}=\delta_{ij}.
\label{eq:model1-def-preview}
\end{align}
Thus changing $N$ changes the total number of microscopic degrees of freedom. In particular, the Hilbert space itself changes according to Eq.~\eqref{eq:hilbert-dim-N}.

The $N$ average in Model 1 should therefore be understood as an average over a family of SYK theories of different sizes. This is the most direct implementation of averaging over the fermion number: changing $N$ changes the total number of Majorana fermions and hence the dimension of the microscopic Hilbert space $
\dim \mathcal H_N = 2^{N/2}$.

This feature, however, makes it important to distinguish two effects. When $N$ is varied in Model 1, we change not only the parameter over which the average is performed, but also the size of the underlying quantum system itself. Therefore, any effect produced by the $N$ average in Model 1 may in principle be tied to the fact that the microscopic Hilbert-space dimension changes with $N$.

To separate these two issues, we introduce a second realization of the $N$ average. In Model 2, we begin with a fixed total number $N^*$ of Majorana fermions and keep the corresponding microscopic Hilbert space fixed. The parameter $N$, with $N<N^*$, then specifies only which subset of the $N^*$ fermions enters the $N$-dependent part of the construction. Thus varying $N$ in Model 2 does not change the total number of microscopic degrees of freedom. Comparing Models 1 and 2 allows us to ask which consequences of the averaging are intrinsic to averaging over $N$, and which rely specifically on changing the total size of the quantum system.

We now define Model 2 more precisely.

\paragraph{Model 2: fixing the total microscopic Hilbert space}
\label{sec:model2-motivation}

The $N$ average in Model 1 should therefore be understood as an average over a family of SYK theories of different sizes. This is the most direct implementation of averaging over the fermion number: changing $N$ changes the total number of Majorana fermions and hence the dimension of the microscopic Hilbert space,
\begin{align}
\dim \mathcal H_N
&=
2^{N/2}.
\end{align}

This feature, however, makes it useful to distinguish two effects. When $N$ is varied in Model 1, we change both the parameter over which the average is performed and the total number of microscopic degrees of freedom. Therefore, an effect observed after averaging over $N$ may in principle depend on the fact that the Hilbert-space dimension itself changes with $N$.

To separate these two effects, we introduce a second realization, which we call Model 2. We first fix the total number of Majorana fermions to be $N^*$,
\begin{align}
\chi_I,
\qquad
I=1,\ldots,N^*,
\qquad
\{\chi_I,\chi_J\}
=
\delta_{IJ}.
\end{align}
The microscopic Hilbert space is therefore the same for every value of $N$ considered in the average,
\begin{align}
\mathcal H_*
&=
\mathcal H_{N^*},
&
\dim\mathcal H_*
&=
2^{N^*/2}.
\end{align}

We then choose an integer $N$ satisfying $N<N^*$ and define the $N$ dependence through the support of the fixed interaction. Let
$J_{I_1\cdots I_q}^{(0,N)}$ denote the fixed $q$-body coupling tensor associated with a given value of $N$. We define it by
\begin{align}
J_{I_1\cdots I_q}^{(0,N)}
&=
\begin{cases}
J_{i_1\cdots i_q}^{(0)},
&
I_1,\ldots,I_q\in\{1,\ldots,N\},
\\[3pt]
0,
&
\text{otherwise}.
\end{cases}
\label{eq:model2-fixed-coupling-support}
\end{align}
Thus, for a given $N$, the fixed interaction involves only the first $N$ fermions, while all $N^*$ fermions remain part of the microscopic Hilbert space.

Equivalently, the corresponding fixed-coupling Hamiltonian can be written as
\begin{align}
H_N^{(0)}
&=
\frac{i^{q/2}}{q!}
\sum_{i_1,\ldots,i_q=1}^{N}
J_{i_1\cdots i_q}^{(0)}
\chi_{i_1}\cdots\chi_{i_q},
\label{eq:model2-fixed-Hamiltonian}
\end{align}
where the operators $\chi_i$ are the first $N$ members of the full set
$\{\chi_I\}_{I=1}^{N^*}$. The Hamiltonians obtained for different values of
$N$ therefore act on the same microscopic Hilbert space $\mathcal H_*$, but
the number of fermions appearing in the fixed interaction changes with $N$.

This is the essential difference between the two models. In Model 1, $N$ is
the total number of fermions, so that changing $N$ also changes the dimension
of the Hilbert space. In Model 2, the total number of fermions is fixed to
$N^*$, and changing $N$ changes only the number of fermions that participate
in the $N$-dependent fixed interaction. Comparing the two models therefore
allows us to ask whether the effects of $N$ averaging are intrinsically tied
to changing the total size of the quantum system, or whether similar effects
can arise while the microscopic Hilbert space is kept fixed.

\section{Collective-field description with fixed couplings}
\label{sec:fixed-coupling-collective-review}

A useful technical issue arises when one tries to study the SYK model at large $N$ while keeping the microscopic couplings fixed. In the ordinary disorder-averaged SYK model, the Gaussian average over the couplings produces an interaction that depends only on the $O(N)$-invariant fermion bilinear. This makes it possible to rewrite the theory in terms of the familiar bi-local collective fields $G$ and $\Sigma$. At fixed coupling, by contrast, the interaction retains the detailed tensor $J_{i_1\cdots i_q}^{(0)}$, and the standard bi-local field $G$ alone is not sufficient to encode this microscopic information.

We developed a convenient way to interpolate between these two situations \cite{Goto:2021wfs}. This construction introduces a partial disorder average as an intermediate device. The resulting theory admits a collective-field description at finite averaging width, while the totally fixed-coupling theory is recovered by taking the averaging width to zero at the end. We review this construction here because it will be the starting point for our treatment of fixed couplings.

\subsection{Bi-local field at fixed coupling}

Consider $N$ Majorana fermions $\chi_i$ satisfying
\begin{align}
\{\chi_i,\chi_j\}
&=
\delta_{ij},
\end{align}
with a fixed $q$-body interaction
\begin{align}
H^{(0)}
&=
i^{q/2}
\sum_{i_1<\cdots<i_q}^{N}
J_{i_1\cdots i_q}^{(0)}
\chi_{i_1}\cdots\chi_{i_q}.
\label{eq:fixed-coupling-H-review}
\end{align}
Here $J_{i_1\cdots i_q}^{(0)}$ is a fixed antisymmetric tensor. If one instead averages the couplings over the usual Gaussian SYK ensemble, the coupling contractions generate the combination
\begin{align}
\left(
\sum_{i=1}^{N}
\chi_i(\tau_1)\chi_i(\tau_2)
\right)^q.
\end{align}
This interaction is naturally expressed in terms of the bi-local field
\begin{align}
G(\tau_1,\tau_2)
&:=
\frac{1}{N}
\sum_{i=1}^{N}
\chi_i(\tau_1)\chi_i(\tau_2).
\label{eq:G-review-definition}
\end{align}
The simplification is a direct consequence of the disorder average: the detailed index dependence of the microscopic couplings has disappeared.

For the fixed Hamiltonian in Eq.~\eqref{eq:fixed-coupling-H-review}, this does not happen. The interaction still contains the specific tensor $J_{i_1\cdots i_q}^{(0)}$. Therefore it cannot, in general, be rewritten solely as a function of $G(\tau_1,\tau_2)$. The problem is thus to find a collective description that keeps track of the fixed-coupling information in addition to the ordinary bi-local sector.

\subsection{Partial disorder averaging}

To construct such a description, introduce auxiliary integration variables $J_{i_1\cdots i_q}$ and average them with a Gaussian distribution centered around the fixed tensor $J_{i_1\cdots i_q}^{(0)}$. We define
\begin{align}
P_\sigma[J;J^{(0)}]
&:=
\exp\left[
-\frac{N^{q-1}}{2(q-1)!}
\sum_{i_1<\cdots<i_q}^{N}
\left(
\frac{J_{i_1\cdots i_q}^{2}}{J^2}
+
\frac{\left(J_{i_1\cdots i_q}-J_{i_1\cdots i_q}^{(0)}\right)^2}{\sigma^2}
\right)
\right],
\label{eq:partial-disorder-P-review}
\end{align}
where $J$ sets the width of the ordinary SYK ensemble and $\sigma$ controls how strongly the couplings are constrained to the fixed values $J_{i_1\cdots i_q}^{(0)}$. For an observable $\mathcal O$, the corresponding normalized average is
\begin{align}
\langle\mathcal O\rangle_J
&:=
\mathcal N_\sigma^{-1}
\int
\prod_{i_1<\cdots<i_q}^{N}
dJ_{i_1\cdots i_q}\,
P_\sigma[J;J^{(0)}]\,
\mathcal O,
\end{align}
where $\mathcal N_\sigma$ is chosen so that $\langle 1\rangle_J=1$.

The two limiting cases have a simple meaning. For $\sigma\to\infty$, the second term in Eq.~\eqref{eq:partial-disorder-P-review} becomes irrelevant and one recovers the ordinary disorder-averaged SYK ensemble. For $\sigma\to0$, the normalized distribution approaches a product of delta functions imposing
\begin{align}
J_{i_1\cdots i_q}
&=
J_{i_1\cdots i_q}^{(0)},
\end{align}
so that the original fixed-coupling theory is recovered. Thus $\sigma$ provides a continuous interpolation between the disorder-averaged and fixed-coupling descriptions.

It is convenient to define an effective coupling $\widetilde J$ by
\begin{align}
\frac{1}{\widetilde J^2}
&:=
\frac{1}{J^2}
+
\frac{1}{\sigma^2}.
\label{eq:Jtilde-review}
\end{align}
After performing the Gaussian integral over $J_{i_1\cdots i_q}$, the fermionic action contains two qualitatively different interaction terms. One is the usual disorder-generated bi-local interaction,
\begin{align}
-\frac{\widetilde J^2}{2qN^{q-1}}
\int d\tau_1d\tau_2
\left(
\sum_{i=1}^{N}
\chi_i(\tau_1)\chi_i(\tau_2)
\right)^q,
\label{eq:bilocal-generated-review}
\end{align}
and the other retains the fixed tensor,
\begin{align}
-\frac{i^{q/2}\widetilde J^2}{\sigma^2}
\int d\tau
\sum_{i_1<\cdots<i_q}^{N}
J_{i_1\cdots i_q}^{(0)}
\chi_{i_1}(\tau)\cdots\chi_{i_q}(\tau).
\label{eq:fixed-term-review}
\end{align}
The first term can be treated by the ordinary bi-local field $G$. The second term is precisely the part that still remembers the fixed microscopic couplings.

\subsection{Fixed couplings as an external source}

We then considered a specific form of the fixed coupling for which the remaining term can also be written in terms of a collective variable. Introduce non-dynamical variables $\theta_i$ satisfying
\begin{align}
\{\theta_i,\theta_j\}
&=
\delta_{ij},
\end{align}
and choose
\begin{align}
J_{i_1\cdots i_q}^{(0)}
&=
\frac{(q-1)!J_0}{i^{q/2}N^{q-1}}
\theta_{i_1}\cdots\theta_{i_q},
\label{eq:J_0}
\end{align}
where $J_0$ is a fixed parameter controlling the strength of this coupling. With this choice, define
\begin{align}
J_\sigma
&:=
\frac{\widetilde J^2J_0}{\sigma^2}.
\label{eq:J_sigma}
\end{align}
Then Eq.~\eqref{eq:fixed-term-review} becomes
\begin{align}
-\frac{J_\sigma}{qN^{q-1}}
\int d\tau
\left(
\sum_{i=1}^{N}
\theta_i\chi_i(\tau)
\right)^q.
\label{eq:fixed-term-local-review}
\end{align}
The fixed-coupling dependence has therefore been rewritten in terms of a single $O(N)$-type contraction between the dynamical fermions $\chi_i$ and the non-dynamical variables $\theta_i$.

This form suggests introducing, in addition to the ordinary bi-local field in Eq.~\eqref{eq:G-review-definition}, a new local collective field
\begin{align}
G_\sigma(\tau)
&:=
\frac{1}{N}
\sum_{i=1}^{N}
\theta_i\chi_i(\tau).
\label{eq:Gsigma-review-definition}
\end{align}
We also introduce conjugate fields $\Sigma(\tau_1,\tau_2)$ and $\Sigma_\sigma(\tau)$ that impose the definitions of $G$ and $G_\sigma$, respectively. Schematically, the corresponding functional identities are
\begin{align}
1
&=
\int DG\,D\Sigma\,
\exp\left[
\frac{1}{2}\operatorname{Tr}
\Sigma\cdot
\left(
NG-
\sum_{i=1}^{N}\chi_i\chi_i
\right)
\right],
\end{align}
and
\begin{align}
1
&=
\int DG_\sigma\,D\Sigma_\sigma\,
\exp\left[
-\operatorname{Tr}
\Sigma_\sigma\cdot
\left(
NG_\sigma-
\sum_{i=1}^{N}\theta_i\chi_i
\right)
\right].
\end{align}
After these identities are inserted, the fermions $\chi_i$ appear only quadratically and can be integrated out. The result is a large-$N$ effective theory written entirely in terms of the collective fields $G$, $\Sigma$, $G_\sigma$, and $\Sigma_\sigma$.

The important point is that the fixed-coupling information has not been discarded. It is carried by the additional local sector $(G_\sigma,\Sigma_\sigma)$, while $(G,\Sigma)$ describes the usual bi-local SYK sector. In the totally disorder-averaged limit $\sigma\to\infty$, Eq.~\eqref{eq:J_sigma} gives $J_\sigma\to0$, and the saddle-point equations set the local sector to the trivial configuration. The ordinary disorder-averaged SYK collective theory is then recovered. In the opposite limit $\sigma\to0$, one has $J_\sigma\to J_0$, and the local collective fields remain nontrivial even though the coupling distribution collapses onto the single fixed tensor $J^{(0)}$.

The role of partial disorder averaging is to provide a collective-field description that can be continued smoothly to the fixed-coupling limit. The usual bi-local fields $G$ and $\Sigma$ capture the disorder-averaged sector, while the additional local fields $G_\sigma$ and $\Sigma_\sigma$ retain the information associated with the fixed microscopic couplings.

The field $G_\sigma(\tau)$ contains one dynamical fermion and one external variable $\theta_i$, whereas $G(\tau_1,\tau_2)$ contains two dynamical fermions. In this sense, $G_\sigma$ may be viewed as a ``half'' of the usual bi-local field. In the two-boundary problem of Ref.~\cite{Goto:2021wfs}, nontrivial saddles of this local sector describe the half-wormhole contribution. In the present work, we keep $\sigma$ finite during the large-$N$ and $N$-averaging analysis and take the fixed-coupling limit $\sigma\to0$ only at the end.

\section{Model 1: $N$ total fermions are all active}
\label{sec:model1}
To determine what averaging over $N$ does to the half-wormhole
contribution, we must compare the averaged two-boundary amplitude
with the product of the averaged one-boundary amplitudes. We
therefore begin with one boundary and keep track of its
$N$-dependent normalization.

\subsection{0D one-point function}
\label{sec:0d-1pt(1)}
Let us consider the zero-dimensional model now. First at large $N$ limit, the zero-dimensional one-point function is given by \cite{Goto:2021wfs}:
	\begin{align}
		\big\la Z \big\ra_J \, = \, \left( \prod_{i=1}^N \th_i \right) \, z_0 \, , 
	\label{eq:Z-0d1pt}
	\end{align}
where $\th_i$ are the Clifford generators which is used to represent external coupling as in (\ref{eq:J_0}), and 
	\begin{align}
		z_0 \, = \, \sqrt{q} \, e^{- N F} \, , \qquad F \, = \, 1 - \left( \frac{1+\log J_\s}{q} \right) \, . 
	\label{eq:z_0}
	\end{align}
We first average the coefficient $z_0(N)$:
	\begin{align}
		\la z_0 \ra_N \, = \, \sqrt{q} \, e^{-\ol{N}\left( F - \frac{\m_0^2}{2} F^2 \right)} \, .
	\label{eq:F(z0)-1}
	\end{align}
When comparing one and two boundaries, we will restore the magnitude $2^{-N/2}$
of the Clifford product before taking the average, since this factor
depends on $N$.

We can also obtain this result from saddle-point evaluation.
In order to do so, we use the following Hubbard-Stratonovich trick
	\begin{align}
		1 \, = \, \int_{-\inf}^{\inf} dG_\s \int_{-i\inf}^{i\inf} \frac{d\S_\s}{2\pi i/N} \, \exp\bigg[ \S_\s \Big( N G_\s - \sum_{i=1}^N \th_i \c_i \Big) \bigg] \, .
 	\end{align}
Then, after integrating out the original Majorana fermions, we can write $z_0$ as
	\begin{align}
		z_0 \, = \, \frac{N}{2\pi i} \int dG_\s d\S_\s \, e^{-N S_J[G_\s, \S_\s]} \, ,
	\end{align}
with
	\begin{align}
		S_J[G_\s, \S_\s] \, = \, - \log(-\S_\s) - \S_\s G_\s - \frac{J_\s}{q} \, (G_\s)^q \, .
	\end{align}
Then, the averaging over $N$ leads to 
	\begin{align}
		\la z_0 \ra_N \, &= \, - \frac{1}{2\pi i} \int dG_\s d\S_\s \, \frac{\pa}{\pa S_J} \Big\la e^{-N S_J[G_\s, \S_\s]} \Big\ra_N \label{eq:F(z0)-2} \\
		&= \, \frac{\ol{N}}{2\pi i} \int dG_\s d\S_\s \Big( 1 - \m_0^2 \, S_J \Big) e^{-\ol{N} S_{\eff}[G_\s, \S_\s]} \, ,
	\end{align}
where
	\begin{align}
		S_{\eff}[G_\s, \S_\s] \, = \, S_J[G_\s, \S_\s] \, - \, \frac{\m_0^2}{2} S_J[G_\s, \S_\s]^2 \, .
	\end{align}
The large $\ol{N}$ saddle-point equations are given by
	\begin{align}
		0 \, &= \, \big(1- \m_0^2 S_J \big) \Big(\S_\s + J_\s G_\s^{q-1} \Big) \, , \\
		0 \, &= \, \big(1- \m_0^2 S_J \big) \left(G_\s + \frac{1}{\S_\s} \right) \, .
	\end{align}
 
We can see that there are two branches of saddle-point solutions. The first branch is the ordinary SYK saddles: $\S_\s = - J_\s G_\s^{q-1}$ and $G_\s = -1/\S_\s$.
The second branch is a new $N$ averaged saddles: $\m_0^2 S_J=1$.

In fact, we can show that the second branch violates the saddle-point condition (\ref{eq:N-sp-condition}). 
Therefore, it does not belong to the regime in which the unrestricted Gaussian integral approximates the average over physical positive sizes. 
In order to show this, we rewrite (\ref{eq:F(z0)-2}) as
	\begin{align}
		\sqrt{2\pi \m^2} \ \la z_0 \ra_N \, &= \, \frac{1}{2\pi i} \int dG_\s d\S_\s dN \, N \, e^{-S_N[N, G_\s, \S_\s]} \, ,
	\end{align}
where 
	\begin{align}
		S_N[N, G_\s, \S_\s] \, = \, N S_J \, + \, \frac{(N-\ol{N})^2}{2\m_0^2 \ol{N}} \, .
	\end{align}
Then, we treat $N$ as also a saddle-point variable, and now the saddle-point equations are given by
	\begin{align}
		N \, &= \, \ol{N} \big(1- \m_0^2 S_J \big) \, , \label{eq:N-saddle-eq} \\
		0 \, &= \, N \Big(\S_\s + J_\s G_\s^{q-1} \Big) \, , \\
		0 \, &= \, N \left(G_\s + \frac{1}{\S_\s} \right) \, .
	\end{align}
If we take the second branch of the saddle-point solutions: $\m_0^2 S_J=1$, the first equation (\ref{eq:N-saddle-eq}) forces to $N=0$.
This violates the saddle-point condition (\ref{eq:N-sp-condition}). Therefore, we should take the ordinary SYK saddles:
	\begin{align}
		G_\s^{(s)} \, = \, J_\s^{-\frac{1}{q}} \, e^{\frac{2m\pi i}{q}} \, , \qquad \S_\s^{(s)} \, = \, - J_\s^{\frac{1}{q}} \, e^{- \frac{2m\pi i}{q}} \, 
	\end{align}
for $m=1,2, \cdots, q$.
The on-shell action of $S_J$ evaluated on these ordinary SYK saddles is given by \cite{Goto:2021wfs}
	\begin{align}
		S_{J,m}^{\onshell} \, = \, F \, + \, \frac{2m \pi i}{q} \, , 
	\end{align}
where $F$ is defined in (\ref{eq:z_0}). 
Therefore, the on-shell action of $S_{\eff}$ is 
	\begin{align}
		S_{\eff,m}^{\onshell} \, = \, S_{J,m}^{\onshell} \, - \, \frac{\m_0^2}{2} \big(S_{J,m}^{\onshell}\big)^2 \, .
	\end{align}

The formal tree-level saddle sum associated with the
continuous effective action is
\begin{align}
\langle z_0\rangle_{N,\mathrm{cont}}^{\rm tree}
&=
\sum_{m=1}^q
e^{-\bar N S_{\rm eff,m}^{\rm on\text{-}shell}}
\notag\\
&=
\sum_{m=1}^q
\int_{-\infty}^{\infty} dN\,
P_\mu(N;\bar N)
e^{-N S_{J,m}^{\rm on\text{-}shell}}.
\end{align}
However, the continuum average need not preserve the phases
of individual saddles on the physical lattice.
For the physical average, we therefore return to the discrete
distribution on $q\mathbb Z_{>0}$,
\[
P_{\rm disc}(N)=
\frac{e^{-(N-\bar N)^2/(2\mu^2)}}
{\displaystyle\sum_{k=1}^{\infty}
 e^{-(qk-\bar N)^2/(2\mu^2)}}.
\]
The ordinary saddle-point solutions found above remain
stationary points of the discretely averaged integrand.\footnote{
The field dependence of the fixed-$N$ integrand is through
$S_J$. For any collective field $\Phi$,
\[
\partial_\Phi
\sum_{N\in q\mathbb Z_{>0}}NP_{\rm disc}(N)e^{-NS_J}
=
-\sum_{N\in q\mathbb Z_{>0}}
N^2P_{\rm disc}(N)e^{-NS_J}\,
\partial_\Phi S_J.
\]
Thus the ordinary saddles satisfying $\partial_\Phi S_J=0$
remain stationary after the discrete average.
}
The physical tree-level saddle sum is then
\begin{align}
\langle z_0\rangle_N^{\rm tree}
&\simeq
\sum_{N\in q\mathbb Z_{>0}}P_{\rm disc}(N)
\sum_{m=1}^q e^{-NS_{J,m}^{\rm on\text{-}shell}}
\notag\\
&=
q\sum_{N\in q\mathbb Z_{>0}}P_{\rm disc}(N)e^{-NF}
\notag\\
&\simeq
q\int_{-\infty}^{\infty}dN\,P_\mu(N;\bar N)e^{-NF}
\notag\\
&=
q\,e^{-\bar N(F-\mu_0^2F^2/2)}.
\label{eq:saddle-summation-trick}
\end{align}
Here we have used the fixed-$N$ saddle sum of
Ref.~\cite{Goto:2021wfs}. The continuum approximation in
the third line is valid for $\mu\gg q$ and
$\bar N-\mu^2 F\gg\mu$.
Including the fixed-$N$ one-loop factor $1/\sqrt q$
reproduces Eq.~\eqref{eq:F(z0)-1}.


\subsection{0D two-point function}
\label{sec:0d-2pt(1)}
Now we study the zero-dimensional two-point partition functions studied in \cite{Goto:2021wfs}.
Using the Hubbard–Stratonovich trick:
	\begin{align}
		1 \, &= \, \int DG_{LR} D\S_{LR} \exp\left[ - \S_{LR} \left( N G_{LR} - \sum_{i=1}^N \c_i^L \c_i^R \right) \right] \nn\\
		&\qquad \quad \times \int \prod_a^{L,R} DG_\s^a D\S_\s^a \exp\left[ - \S_\s^a \left( N G_\s^a - \sum_{i=1}^N \th_i \c_i^a \right) \right] \, ,
 	\end{align}
we obtain
	\begin{align}
		\big\la Z_L Z_R \big\ra_J \, = \, \int dG_{LR} d\S_{LR} \int \prod_a^{L,R} dG_\s^a d\S_\s^a \, e^{-N S_J[G_{LR}, \S_{LR}, G_\s, \S_\s]} \, ,
 	\end{align}
with
	\begin{align}
		S_J \, &= \, - \log\S_{LR} \, + \, \S_{LR} G_{LR} \, - \, \frac{1}{q} \big(G_{LR} \big)^q
        \, + \, \sum_{a=L,R}\left( \S_\s^a G_\s^a - \frac{1}{q} (G_\s^a)^q \right) \nn\\
        &\qquad - \, \l_\s \, G_{LR} \S_\s^L \S_\s^R \, - \, \frac{2}{q} \, \log \wtd{J} \, ,
	\label{eq:S_J-model1}
    \end{align}
where we exponentiated the $\wtd{J}^{2N/q}$ factor coming from the measure and
	\begin{align}
		\l_\s \, := \, \frac{1}{2} \left( \frac{J_\s}{\wtd{J}} \right)^{\frac{2}{q}} \, .
	\label{eq:lambda_sigma}
	\end{align}
Then, we take the averaging over $N$, which leads to
	\begin{align}
		\big\la Z_L Z_R \big\ra_{J,N} \, = \, \int dG_{LR} d\S_{LR} \int \prod_a^{L,R} dG_\s^a d\S_\s^a \, e^{-\ol{N} S_{\eff}[G_{LR}, \S_{LR}, G_\s, \S_\s]} \, ,
	\end{align}
with
	\begin{align}
		S_{\eff} \, = \, S_J \, - \, \frac{\m_0^2}{2} \, S_J^2 \, .
	\end{align}
The large $\ol{N}$ saddle-point equations of $S_{\eff}$ are written as
	\begin{align}
		0 \, &= \, \Big( 1 - \m_0^2 S_J \Big) \Big( \S_{LR} \, - \, G_{LR}^{q-1} \, - \, \l_\s \, \S_\s^L \S_\s^R \Big) \, , \\[2pt]
		0 \, &= \, \Big( 1 - \m_0^2 S_J \Big) \bigg( G_{LR} \, - \, \frac{1}{\S_{LR}} \bigg) \, , \\[2pt]
		0 \, &= \, \Big( 1 - \m_0^2 S_J \Big) \bigg( \S_\s^a \, - \, (G_\s^a)^{q-1} \bigg) \, , \\
		0 \, &= \, \Big( 1 - \m_0^2 S_J \Big) \bigg( G_\s^L \, - \, \l_\s \, G_{LR} \S_\s^R \bigg) \, , \\
		0 \, &= \, \Big( 1 - \m_0^2 S_J \Big) \bigg( G_\s^R \, - \, \l_\s \, G_{LR} \S_\s^L \bigg) \, .
	\end{align}
There is a branch of saddle-point solutions which sets $\m_0^2 S_J = 1$, but we can show that this branch violates the saddle-point condition (\ref{eq:N-sp-condition}) as in the previous subsection. 
In order to show this, we rewrite $\big\la Z_L Z_R \big\ra_{J,N}$ as
	\begin{align}
		\sqrt{2\pi \m^2} \ \big\la Z_L Z_R \big\ra_{J,N}
		\, = \, \int dN dG_{LR} d\S_{LR} \int \prod_a^{L,R} dG_\s^a d\S_\s^a \, e^{- S_N[N, G_{LR}, \S_{LR}, G_\s, \S_\s]} \, ,
	\end{align}
with
	\begin{align}
		S_N \, = \, N S_J \, + \, \frac{(N-\ol{N})^2}{2\m_0^2 \ol{N}} \, .
	\end{align}
Then, we treat $N$ as also a saddle-point variable. For variation of $N$ leads to
	\begin{align}
		N \, = \, \ol{N} \big(1- \m_0^2 S_J \big) \, .
	\label{eq:N-saddle}
    \end{align}
If we take the saddle-point solutions which give $\m_0^2 S_J = 1$, the equation forces to $N=0$.
This violates the saddle-point condition (\ref{eq:N-sp-condition}).
Therefore, the saddle-point equations contain only the saddles of the original saddles discussed in \cite{Goto:2021wfs}.

The wormhole saddles discussed in \cite{Goto:2021wfs} are given by
	\begin{align}
		G_\s^L \, = \, G_\s^R \, = \, \S_\s^L \, = \, \S_\s^R \, = \, 0 \, ,
	\end{align}
and 
	\begin{align}
		G_{LR} \, = \, e^{\frac{2m\pi i}{q}} \, , \qquad \S_{LR} \, = \, e^{-\frac{2m\pi i}{q}} \, , \qquad (m \, = \, 1, 2, \cdots, q)
	\end{align}
The on-shell action for these wormhole saddles is given by
	\begin{align}
		S_{J, \textrm{WH}, m}^{\onshell} \, &= \, \wtd{F} \, + \, \frac{2m\pi i}{q} \, , \qquad \wtd{F} \, = \, 1 \, - \, \left( \frac{1+2\log \wtd{J}}{q} \right) \, , \\
		S_{\eff, \textrm{WH}, m}^{\onshell} \, &= \, S_{J, \textrm{WH}, m}^{\onshell} \, - \, \frac{\m_0^2}{2} \Big( S_{J, \textrm{WH}, m}^{\onshell} \Big)^2 \, .
	\end{align}
Therefore, the wormhole contribution to the averaged two-point function is given by
	\begin{align}
		\big\la Z_L Z_R \big\ra_{J,N}^{\textrm{WH}} \, 
        &= \, \sum_{m=1}^q e^{-\ol{N} \left[ S_{J, \textrm{WH}, m}^{\onshell} - \frac{\m_0^2}{2} \big(S_{J, \textrm{WH}, m}^{\onshell} \big)^2 \right]} \nn\\
		&\approx q \, e^{-\ol{N} \left( \wtd{F} - \frac{\m_0^2}{2} \wtd{F}^2 \right)} \, ,
	\label{eq:<Z_LZ_R>_WH}
    \end{align}
where we also used the saddle summation trick discussed in (\ref{eq:saddle-summation-trick}).
We note that 
	\begin{align}
		e^{-\ol{N} \wtd{F}} \, = \, \wtd{J\,}{}^{\frac{2\ol{N}}{q}} \, e^{-\ol{N}\big(1- \frac{1}{q}\big)} \, ,
	\end{align}
and $\wtd{J} \to 0$ when $\s \to 0$. Therefore, this wormhole saddles do not contribute when the coupling $J_{i_1 \cdots i_q}$ is fixed.
\footnote{
However, the factor $e^{\ol{N}\m_0^2\wtd{F}^2/2}$ in (\ref{eq:<Z_LZ_R>_WH}) diverges in the limit $\s \to 0$ (i.e. $\wtd{J} \to 0$) with fixed $\m_0$.
This divergence is due to the unrestricted Gaussian $N$-integral approximation, and from (\ref{eq:N-saddle}) we can see that this limit sends the saddle-point value of $N$ to negative infinity.
In order to keep $N$ positive, we need to scale $\m_0$ as well when $\s \to 0$.
This recovers the conclusion for the wormhole contributions obtained in the main text.
}

Next we consider the half-wormhole saddles.
In the fixed coupling limit ($\s \to 0$), these saddles are given by \cite{Goto:2021wfs} 
	\begin{align}
		G_{LR} \, \approx \, \l_\s^{-1} \, e^{\frac{2n\pi i}{q}} \, , \qquad \S_{LR} \, \approx \, \l_\s \, e^{-\frac{2n\pi i}{q}} \, , \qquad (n \, = \, 1, 2, \cdots, q)
	\end{align}
with 
	\begin{align}
		\big\{ G_\s^L \, , \, G_\s^R \, , \, \S_\s^L \, , \, \S_\s^R \big\} \, \approx \, \big\{1 \, , \, e^{\frac{2n \pi i}{q}} \, , \, 1 \, , \, e^{-\frac{2n\pi i}{q}} \big\} 
		\quad \textrm{or} \quad \big\{e^{\frac{2n \pi i}{q}} \, , \, 1 \, , \, e^{-\frac{2n\pi i}{q}} \, , \, 1 \big\} \, .
	\end{align}
Then the on-shell action for these half-wormhole saddles in the $\s \to 0$ limit are computed as
	\begin{align}
		S_{J, \textrm{HW}, n}^{\onshell} \, &\approx \, F_\s \, + \, \frac{2n\pi i}{q} \, , \qquad
        F_\s \, = \, 2F + \log 2 \, = \, 2 \left( 1 - \frac{1}{q} \right) \, - \, \log \left( \frac{J_\s^{2/q}}{2} \right) \, , \\
		S_{\eff, \textrm{HW}, n}^{\onshell} \, &= \, S_{J, \textrm{HW}, n}^{\onshell} \, - \, \frac{\m_0^2}{2} \Big( S_{J, \textrm{HW}, n}^{\onshell} \Big)^2 \, .
	\end{align}
Therefore, the half-wormhole contribution to the averaged two-point function in the $\s \to 0$ limit is given by
	\begin{align}
		\big\la Z_L Z_R \big\ra_{J,N}^{\textrm{HW}}
		\, &\approx  \, \sum_{n=1}^q e^{-\ol{N} \left[ S_{J, \textrm{HW}, n}^{\onshell} - \frac{\m_0^2}{2} \big(S_{J, \textrm{HW}, n}^{\onshell} \big)^2 \right]} \nn\\
		&\approx q \, e^{-\ol{N} \left( F_\s - \frac{\m_0^2}{2} F_\s^2 \right)} \, ,
	\end{align}
where we again used the saddle summation trick discussed in (\ref{eq:saddle-summation-trick}).

In order to diagnose factorization, the one- and two-boundary
quantities should be defined with the same $N$-dependent normalization.
In the scalar Clifford sector, the magnitude of
$\prod_{i=1}^{N}\theta_i$ is $2^{-N/2}$, up to an $N$-dependent phase,
which we assume to be fixed on the allowed subsequence of $N$'s.
Using $F_\sigma=2F+\log 2$, the one-boundary amplitude at fixed $N$
can therefore be written as
\begin{align}
Z_N^{\rm scalar}
&=
2^{-N/2}z_0(N)
=
\sqrt{q}\,e^{-N F_\sigma/2}.\label{eq:model1-scalar-Z}
\end{align}
Its Gaussian $N$-average is
\begin{align}
\big\la Z \big\ra_{J,N}
&=
\sqrt{q}\,
\exp\left[
-\frac{\bar N F_\sigma}{2}
+\frac{\mu^2 F_\sigma^2}{8}
\right].
\label{eq:<Z>_{J,N}}
\end{align}

On the other hand, after summing the saddle phases, the half-wormhole contribution is
\begin{align}
\big\la Z_L Z_R \big\ra_{J,N}^{\rm HW}
&\simeq
q\,
\exp\left[
-\bar N F_\sigma
+\frac{\mu^2 F_\sigma^2}{2}
\right].
\end{align}
Hence
\begin{align}
\big\la Z_L Z_R \big\ra_{J,N}^{\rm HW}
-
\big\la Z \big\ra_{J,N}^{\,2}
&=
q\,e^{-\bar N F_\sigma}
\left[
e^{\mu^2F_\sigma^2/2}
-
e^{\mu^2F_\sigma^2/4}
\right].
\end{align}
The difference vanishes for $\mu\to0$, while for $\mu>0$ the common
$N$-average generates a nonfactorizing contribution. Thus the
nonfactorization is the covariance induced by averaging the two
$N$-dependent boundary amplitudes over the same fluctuating $N$.

The significance of this result is that a connected two-boundary contribution emerges from the half-wormhole sector even in the fixed-coupling limit, where the ordinary wormhole contribution disappears. At each fixed $N$, the two half-wormhole amplitudes reproduce the factorized answer. After averaging over a common $N$, however, this sector no longer reproduces the product of the individually averaged one-boundary amplitudes. The difference can naturally be interpreted as an effective wormhole-like contribution originating from the half-wormhole sector.

In this sense, $N$-averaging provides an alternative to conventional disorder averaging for generating connected two-boundary correlations. The averaging reorganizes the contributions of the existing saddles rather than introducing a new branch of saddle-point solutions.

\section{Model 2: $N$ active fermions out of $N^*$ total fermions}
\label{sec:model2}

Model 2 provides a complementary realization of the $N$ average in which the total microscopic Hilbert space is kept fixed while the number $N$ of fermions carrying the fixed-coupling data is varied. We derive the collective-field action and the corresponding saddle-point equations at nonzero averaging width $\mu_0$. In particular, the half-wormhole sector is described by a self-consistency equation that incorporates the effect of $N$-averaging through $\xi_{\rm eff}$, whose exact form is discussed in Appendix~\ref{app:exact}. We then consider the $\mu_0=0$ limit to make the role of the spectator sector particularly transparent and to examine the factorization structure in the fixed-coupling limit.
\subsection{1D one-point function}
\label{sec:1d-1pt}
Now we consider the SYK model with $N^*$ fermions $\c_I$ where $I=1, 2, \cdots, N^*$.
However, we restrict the fixed coupling $J_{I_1 \cdots I_q}^{(0)}$ has non-zero value when all indices are in the range of $I=1, 2, \cdots N$ where $N<N^*$. Namely
	\begin{align}
		J_{i_1 \cdots i_q}^{(0)} \, \ne \, 0 \qquad (\textrm{for}\quad i \, = \, 1, 2, \cdots, N) \, , \qquad \textrm{all\ other\quad } J_{I_1 \cdots I_q}^{(0)} \, = \, 0 \, .
 	\label{eq:J0-restriction}
	\end{align}
Then, the original partition function is written as 
	\begin{align}
		Z \, = \, \int D\c_I \, e^{-S}
		\, = \, \int D\c_I \, \exp\left[ - \frac{1}{2} \int d\t \sum_{I=1}^{N^*} \c_I \pa_\t \c_I \, + \, i^{\frac{q}{2}} \int d\t \sum_{I_1<\cdots<I_q}^{N^*} J_{I_1 \cdots I_q} \, \c_{I_1} \cdots \c_{I_q} \right] \, .
 	\end{align}
Taking the partial disorder-averaging of this partition function, we obtain
	\begin{align}
		\big\la Z \big\ra_J \, = \, \int D\c_I \, e^{-S_J[\c]} \, ,
 	\end{align}
where
	\begin{align}
		S_J[\c] \, &= \, \frac{1}{2} \int d\t \sum_{I=1}^{N^*} \c_I \pa_\t \c_I
        \, - \, \frac{\wtd{J}^2}{2q(N^*)^{q-1}} \int d\t_1 d\t_2 \left( \sum_{I=1}^{N^*} \c_I(\t_1) \c_I(\t_2) \right)^q \nn\\
		&\qquad - \, \frac{i^{\frac{q}{2}}\wtd{J}^2}{\s^2} \int d\t \sum_{i_1<\cdots<i_q}^N J_{i_1 \cdots i_q}^{(0)} \, \c_{i_1} \cdots \c_{i_q} \, .
 	\end{align}
We note that in the last term, we could have summations $\sum_{I_1<\cdots<I_q}^{N^*}$, but $J_{I_1 \cdots I_q}^{(0)}$ are all zero when one of the index is out of the range of (\ref{eq:J0-restriction}).
Therefore, we could consistently write the term in terms of the summations $\sum_{i_1<\cdots<i_q}^N$.

Then as in section~\ref{sec:model1}, we consider a specific form of the external coupling $J_{i_1 \cdots i_q}^{(0)}$ given in (\ref{eq:J_0}).
After using this decomposition, we have the effective action
	\begin{align}
		S_J[\c] \, &= \, \frac{1}{2} \int d\t \sum_{I=1}^{N^*} \c_I \pa_\t \c_I
        \, - \, \frac{\wtd{J}^2}{2q(N^*)^{q-1}} \int d\t_1 d\t_2 \left( \sum_{I=1}^{N^*} \c_I(\t_1) \c_I(\t_2) \right)^q \nn\\
		&\qquad - \, \frac{J_\s}{qN^{q-1}} \int d\t \left( \sum_{i=1}^N \th_i \c_i(\t) \right)^q \, ,
 	\end{align}
where $\wtd{J}$ and $J_\s$ are defined in (\ref{eq:J_sigma}).
Now we would like to use the Hubbard-Stratonovich trick. However in general the propagators of the active fermions $\c_I$ ($I=1,2,\cdots, N$) and the spectator fermions $\c_I$ ($I=N+1, \cdots, N^*$) are different.
Therefore it is natural to introduce two types of bi-local fields as
	\begin{align}
		1 \, &= \, \int DG_A DG_B DG_\s \, \d\left( G_A - \frac{1}{N} \sum_{I=1}^N \c_I \c_I \right) \d\left( G_B - \frac{1}{M} \sum_{I=N+1}^{N^*} \c_I \c_I \right) \d\left( G_\s - \frac{1}{N} \sum_{i=1}^N \th_i \c_i \right) \nn\\
		&= \, \int DG_A DG_B DG_\s D\S_A D\S_B D\S_\s \, \exp\left[ - \Tr \, \S_\s \cdot \left( N G_\s - \sum_{i=1}^N \th_i \c_i \right)\right] \nn\\
        &\quad \times \exp\left[ - \frac{1}{2} \Tr \, \S_A \cdot \left( N G_A - \sum_{I=1}^N \c_I \c_I \right)
		- \frac{1}{2} \Tr \, \S_B \cdot \left( M G_B - \sum_{I=N+1}^{N^*} \c_I \c_I \right) \right] \, ,
 	\label{eq:HS-trick}
	\end{align}
where we defined $M :=N^* - N$.
The on-shell value of $G_A$ represents the propagator of active fermions ($I=1,\cdots, N$) and the on-shell value of $G_B$ represents the propagator of spectator fermions ($I=N+1, \cdots, N^*$).
Using this trick for the partially disorder-averaged partition function and performing the Gaussian integral for $\c_i$, we obtain
	\begin{align}
		\big\la Z \big\ra_J \, = \, \int DG_A DG_B DG_\s D\S_A D\S_B D\S_\s \, e^{-S_J[G_A, G_B, G_\s, \S_A, \S_B, \S_\s]} \, ,
 	\end{align}
with
	\begin{align}
		S_J \, &= \,  - \frac{1}{2} \int d\t \Big[ N \pa_\t G_A(\t, \t') + M \pa_\t G_B(\t, \t') \Big]_{\t'\to\t} - \frac{N}{2}\Tr\log\left(\S_A + \frac{\S_\s\S_\s}{2} \right) - \frac{M}{2}\Tr\log\S_B \nn\\
		&\quad + \frac{1}{2} \int d\t_1 d\t_2 \bigg[ N \S_A(\t_1, \t_2) G_A(\t_1, \t_2) + M \S_B(\t_1, \t_2) G_B(\t_1, \t_2) \\
        &\qquad - \frac{\wtd{J}^2}{q(N^*)^{q-1}} \Big( N G_A(\t_1, \t_2) + M G_B(\t_1, \t_2) \Big)^q \bigg]
		\, + N \int d\t \left[ \S_\s(\t) G_\s(\t) - \frac{J_\s}{q} G_\s(\t)^q \right] \, . \nn
	\end{align}
Now, as in Ref.~\cite{Goto:2021wfs}, we shift the bilocal field as $
\Sigma_A(\tau_1,\tau_2)
\longrightarrow
\Sigma_A(\tau_1,\tau_2)
-\frac{1}{2}\Sigma_\sigma(\tau_1)\Sigma_\sigma(\tau_2)$. The disorder-induced interaction depends on $G_A$ and $G_B$ through
the sum $N G_A+(N^*-N)G_B$ over all fermions. Dividing by $N^*$
gives the propagator per fermion. We use this as one variable and
retain the propagator of the first $N$ fermions as the other $\S_\s$. 
The disorder-induced interaction depends on $G_A$ and $G_B$ through
the sum $N G_A+(N^*-N)G_B$ over all fermions. Dividing by $N^*$
gives the propagator per fermion. We use this as one variable and
retain the propagator of the first $N$ fermions as the other.
Therefore, it is convenient to make field redefinitions as
	\begin{align}
		G_{\act} \, := \, G_A \, , \qquad G_{\tot} \, := \, \frac{N G_A+MG_B}{N^*} \, , \qquad \S_{\act} \, := \, \S_A - \S_B \, , \qquad \S_{\tot} \, := \, \S_B \, .
	\end{align}
Now the on-shell value of $G_{\tot}$ represents the propagator of all fermions ($I=1,\cdots, N^*$).
This leads to
	\begin{align}
		S_J \, &= \,  - \frac{N^*}{2} \int d\t \Big[ \pa_\t G_{\tot}(\t, \t') \Big]_{\t'\to\t} - \frac{N^*}{2}\Tr\log\S_{\tot} \nn\\
		&\quad + \frac{N^*}{2} \int d\t_1 d\t_2 \left[ \S_{\tot}(\t_1, \t_2) G_{\tot}(\t_1, \t_2) - \frac{\wtd{J}^2}{q} G_{\tot}(\t_1, \t_2)^q \right] \, + \, N F_{\act} \, ,
	\end{align}
where contributions from active fermions are all combined into $F_{\act}$ s
	\begin{align}
		F_{\act} \, &= \, \frac{1}{2} \int d\t_1 d\t_2 \left( \S_{\act}(\t_1, \t_2) - \frac{1}{2} \S_\s(\t_1) \S_\s(\t_2) \right) G_{\act}(\t_1, \t_2) \nn\\
		&\quad + \int d\t \left[ \S_\s(\t) G_\s(\t) - \frac{J_\s}{q} G_\s(\t)^q \right] - \frac{1}{2}\Tr\log\Big(1 + \S_{\tot}^{-1} \S_{\act} \Big) \, .
	\end{align}

Finally, we take the averaging over $N$, which leads to
	\begin{align}
		\big\la Z \big\ra_{J,N} \, = \, \int DG_{\tot} DG_{\act} DG_\s D\S_{\tot} D\S_{\act} D\S_\s \, e^{-N^* S_{\eff}[G_{\tot}, G_{\act}, G_\s, \S_{\tot}, \S_{\act}, \S_\s]} \, ,
 	\label{eq:F(Z_J)}
	\end{align}
with
	\begin{align}
		S_{\eff} \, &= \, - \frac{1}{2} \int d\t \Big[ \pa_\t G_{\tot}(\t, \t') \Big]_{\t'\to\t} \, - \, \frac{1}{2}\Tr\log(\S_{\tot} ) \nn\\
		&\quad + \frac{1}{2} \int d\t_1 d\t_2 \left( \S_{\tot}(\t_1, \t_2) G_{\tot}(\t_1, \t_2) - \frac{\wtd{J}^2}{q} G_{\tot}(\t_1, \t_2)^q \right) \, + \, \x F_{\act} \, - \, \frac{\x \, \m_0^2}{2} \, F_{\act}^2 \, ,
	\end{align}
where we introduced
	\begin{align}
		\ol{N} \, = \, \x \, N^* \, , \qquad (0 \, < \, \x \, < \, 1)
	\end{align}
This parameter $\x$ represents the amount of mean value of active fermions out of the $N^*$ total fermions.
The saddle-point equations of $S_{\eff}$ are written as
	\begin{align}
		\S_{\tot}(\t_1, \t_2) \, &= \, -\pa_{\t_1} \d(\t_1 - \t_2) \, + \, \wtd{J}^2 \, G_{\tot}(\t_1, \t_2)^{q-1} \, , \\[2pt]
		G_{\tot}(\t_1, \t_2) \, &= \, (1-\x_{\eff}) \S_{\tot}^{-1}(\t_2, \t_1) \, + \, \x_{\eff} (\S_{\tot} + \S_{\act})^{-1}(\t_2, \t_1) \, , \\[2pt]
		0 \, &= \, \Big(1- \m_0^2 F_{\act} \Big) \left( \S_{\act}(\t_1, \t_2) \, - \, \frac{1}{2} \, \S_\s(\t_1) \S_\s(\t_2) \right) \, , \\[2pt]
		0 \, &= \, \Big(1- \m_0^2 F_{\act} \Big) \bigg( G_{\act}(\t_1, \t_2) \, - \, (\S_{\tot} + \S_{\act})^{-1}(\t_2, \t_1) \bigg) \, , \\[2pt]
		0 \, &= \, \Big(1- \m_0^2 F_{\act} \Big) \bigg( \S_\s(\t) \, - \, J_\s \, G_\s(\t)^{q-1} \bigg) \, , \\[2pt]
		0 \, &= \, \Big(1- \m_0^2 F_{\act} \Big) \bigg( G_\s(\t) \, - \, \frac{1}{2} \int d\t' \, G_{\act}(\t, \t') \S_\s(\t') \bigg) \, ,
	\end{align}
where we introduced
	\begin{align}
		\x_{\eff} \, = \, \x \big(1-\m_0^2 F_{\act} \big) \, .
	\end{align}

There is a brach of saddle-point solutions which sets $\m_0^2 F_{\act} = 1$, but we can show that this branch violates the saddle-point condition (\ref{eq:N-sp-condition}). 
In order to show this, we rewrite (\ref{eq:F(Z_J)}) as
	\begin{align}
		\big\la Z \big\ra_{J,N} \, = \, \int DG_{\tot} DG_{\act} DG_\s D\S_{\tot} D\S_{\act} D\S_\s dN \, e^{-S_N[G_{\tot}, G_{\act}, G_\s, \S_{\tot}, \S_{\act}, \S_\s, N]} \, ,
	\end{align}
with
	\begin{align}
		S_N \, = \, N F_{\act} \, + \, \frac{(N-\ol{N})^2}{2\m_0^2 \ol{N}} \, + \, \cdots \, ,
	\end{align}
where the ellipsis denotes terms which do not contain $N$.
Then, we treat $N$ as also a saddle-point variable.
For variation of $N$ leads to
	\begin{align}
		N \, = \, \ol{N} \big(1- \m_0^2 F_{\act} \big) \, .
	\end{align}
If we take the saddle-point solutions which give $\m_0^2 F_{\act}=1$, the equation forces to $N=0$.
Therefore, this branch violates the saddle-point condition (\ref{eq:N-sp-condition}).

\subsection{0D one-point function}
\label{sec:0d-1pt(2)}
The one-point function in the zero-dimensional model is given by \cite{Goto:2021wfs}
	\begin{align}
		\big\la Z \big\ra_J \, = \, \bigg( \, \frac{\wtd{J}}{\s} \, \bigg)^{\frac{2N^*}{q}} \, \textrm{PF}_{N^*}\Big( J^{(0)}_{I_1 \cdots I_q} \Big) \, , 
	\end{align}
In this model, we have
	\begin{align}
		J_{I_1 \cdots I_q}^{(0)} \, = \, 0 \, ,
	\end{align}
whenever at least one $I$ lies in the spectator range $N+1,\cdots ,N^*$. Therefore, we have 
	\begin{align}
		\textrm{PF}_{N^*}\Big( J^{(0)}_{I_1 \cdots I_q} \Big) \, = \, 0 \, , \qquad \textrm{for}\ \ N \, < \, N^*
	\end{align}
Hence, we conclude
	\begin{align}
		\big\la Z_{N<N^*} \big\ra_J \, = \, 0 \, .
	\label{eq:<Z>(N<N*)}
	\end{align}
To see why Eq.~\eqref{eq:<Z>(N<N*)} vanishes, consider a spectator fermion,
say $\chi_{N+1}$. It is integrated over, but it does not appear
in the fixed interaction. After the disorder average, the one-boundary integrand is independent
of the spectator variable $\chi_{N+1}$. The integral over
$\chi_{N+1}$ therefore vanishes because $\int d\chi_{N+1}\,1=0$. With two
boundaries, the same random coupling can occur once on the left
and once on the right. Averaging this coupling can then produce a
term containing both $\chi_{N+1}^L$ and $\chi_{N+1}^R$, which are
distinct Grassmann variables. We now examine how this two-boundary
contribution behaves as the disorder width tends to zero.

\subsection{1D two-point function}
\label{sec:1d-2pt}
Now let us study the two-point partition functions of the partition functions:
	\begin{align}
		Z_L Z_R \, = \, \int D\c_I^L D\c_I^R \, \exp\left[ - \frac{1}{2} \sum_{a=L,R} \int d\t \sum_{I=1}^{N^*} \c_I^a \pa_\t \c_I^a
		\, + \, i^{\frac{q}{2}} \sum_{a=L,R} \int d\t \sum_{I_1<\cdots<I_q}^{N^*} J_{I_1 \cdots I_q} \, \c_{I_1}^a \cdots \c_{I_q}^a \right] \, .
 	\end{align}
Taking the partial disorder-averaging of this two-point function, we obtain
	\begin{align}
		\big\la Z_L Z_R \big\ra_J \, = \, \int D\c_I^L D\c_I^R \, e^{-S_J[\c^L, \c^R]} \, ,
 	\end{align}
where
	\begin{align}
		S_J[\c^L, \c^R] \, &= \, \frac{1}{2} \sum_{a=L,R} \int d\t \sum_{I=1}^{N^*} \c_I^a \pa_\t \c_I^a
		\, - \, \frac{\wtd{J}^2}{2q(N^*)^{q-1}} \sum_{a,b}^{L,R} \int d\t_1 d\t_2 \left( \sum_{I=1}^{N^*} \c_I^a(\t_1) \c_I^b(\t_2) \right)^q \nn\\
		&\qquad - \, \frac{J_\s}{qN^{q-1}} \sum_{a=L,R} \int d\t \left( \sum_{i=1}^N \th_i \c_i^a(\t) \right)^q \, .
 	\end{align}
Now we introduce the Hubbard-Stratonovich trick:
	\begin{align}
		1 \, &= \, \int \prod_{a,b}^{L,R} DG_{ab}^A DG_{ab}^B \, \d\left( G_{ab}^A - \frac{1}{N} \sum_{I=1}^N \c_I^a \c_I^b \right) \d\left( G_{ab}^B - \frac{1}{M} \sum_{I=N+1}^{N^*} \c_I^a \c_I^b \right) \nn\\
		&\qquad \times \int \prod_a^{L,R} DG_a^\s \, \d\left( G_a^\s - \frac{1}{N} \sum_{i=1}^N \th_i \c_i^a \right) \nn\\
		&= \, \int \prod_{a,b}^{L,R} DG_{ab}^A DG_{ab}^B D\S_{ab}^A D\S_{ab}^B \nn\\
        &\qquad \times \exp\left[ - \frac{1}{2} \Tr \, \S_{ab}^A \cdot \left( N G_{ab}^A - \sum_{I=1}^N \c_I^a \c_I^b \right)
		- \frac{1}{2} \Tr \, \S_{ab}^B \cdot \left( M G_{ab}^B - \sum_{I=N+1}^{N^*} \c_I^a \c_I^b \right) \right] \nn\\
		&\qquad \times \int \prod_a^{L,R} DG_a^\s D\S_a^\s \exp\left[ - \Tr \, \S_\s \cdot \left( N G_a^\s - \sum_{i=1}^N \th_i \c_i^a \right) \right] \, .
	\end{align}
Then, performing the Gaussian integral for $\c_i$, we obtain
	\begin{align}
		\big\la Z_L Z_R \big\ra_J \, = \, \int \prod_{a,b}^{L,R} DG_{ab}^A DG_{ab}^B D\S_{ab}^A D\S_{ab}^B \int \prod_a^{L,R} DG_a^\s D\S_a^\s \, e^{-S_J[G^A, G^B, G^\s, \S^A, \S^B, \S^\s]} \, ,
 	\end{align}
with
	\begin{align}
		S_J \, &= \, - \frac{1}{2} \sum_{a=L,R} \int d\t \Big[ N \pa_\t G_{aa}^A(\t, \t') + M \pa_\t G_{aa}^B(\t, \t') \Big]_{\t'\to\t}
		- \frac{N}{2} \Tr\log\left(\S^A + \frac{\S^\s\S^\s}{2} \right) - \frac{M}{2} \Tr\log\S^B \nn\\
		&\quad + \frac{1}{2} \sum_{a,b}^{L,R} \int d\t_1 d\t_2 \bigg[ N \S_{ab}^A(\t_1, \t_2) G_{ab}^A(\t_1, \t_2) + M \S_{ab}^B(\t_1, \t_2) G_{ab}^B(\t_1, \t_2) \\
		&\qquad - \frac{\wtd{J}^2}{q(N^*)^{q-1}} \Big( N G_{ab}^A(\t_1, \t_2) + M G_{ab}^B(\t_1, \t_2) \Big)^q \bigg]
		\, + \, N \sum_{a=L,R} \int d\t \left[ \S_a^\s(\t) G_a^\s(\t) - \frac{J_\s}{q} G_a^\s(\t)^q \right] \, , \nn
	\end{align}
where the trace is taken over the both bi-local time $(\t_1, \t_2)$ and the indices $a,b = L, R$. 
As in the one-point function, we shift the field by $\S_A \to \S_A - \frac{1}{2} \S_\s \S_\s$. 
Furthermore, we also introduce the field redefinitions as
	\begin{align}
		G_{ab}^{\act} \, := \, G_{ab}^A \, , \qquad G_{ab}^{\tot} \, := \, \frac{N G_{ab}^A+MG_{ab}^B}{N^*} \, , \qquad \S_{ab}^{\act} \, := \, \S_{ab}^A - \S_{ab}^B \, , \qquad \S_{ab}^{\tot} \, := \, \S_{ab}^B \, .
	\end{align}
This leads to
	\begin{align}
		S_J \, &= \, - \frac{N^*}{2} \sum_{a=L,R} \int d\t \Big[ \pa_\t G_{aa}^{\tot}(\t, \t') \Big]_{\t'\to\t} - \frac{N^*}{2} \Tr\log\S^{\tot} \nn\\
		&\quad + \frac{N^*}{2} \sum_{a,b}^{L,R} \int d\t_1 d\t_2 \left[ \S_{ab}^{\tot}(\t_1, \t_2) G_{ab}^{\tot}(\t_1, \t_2) - \frac{\wtd{J}^2}{q} G_{ab}^{\tot}(\t_1, \t_2)^q \right] \, + \, N F_{\act} \, ,
	\end{align}
with
	\begin{align}
		F_{\act} \, &= \, \frac{1}{2} \sum_{a,b}^{L,R} \int d\t_1 d\t_2 \left( \S_{ab}^{\act}(\t_1, \t_2) - \frac{1}{2} \S_a^\s(\t_1) \S_b^\s(\t_2) \right) G_{ab}^{\act}(\t_1, \t_2) \nn\\
		&\quad + \int d\t \sum_{a=L,R} \left[ \S_a^\s(\t) G_a^\s(\t) - \frac{J_\s}{q} G_a^\s(\t)^q \right] - \frac{1}{2} \Tr\log\Big(1 + (\S^{\tot})^{-1} \S^{\act} \Big) \, .
	\end{align}

Finally, we take the averaging over $N$, which leads to
	\begin{align}
		\big\la Z_L Z_R \big\ra_{J,N}
		\, = \, \int \prod_{a,b}^{L,R} DG_{ab}^{\tot} DG_{ab}^{\act} D\S_{ab}^{\tot} D\S_{ab}^{\act} \int \prod_a^{L,R} DG_a^\s D\S_a^\s \, e^{-N^* S_{\eff}[G^{\tot}, G^{\act}, G^\s, \S^{\tot}, \S^{\act}, \S^\s]} \, ,
	\end{align}
with
	\begin{align}
		S_{\eff} \, &= \, - \frac{1}{2} \sum_{a=L,R} \int d\t \Big[ \pa_\t G_{aa}^{\tot}(\t, \t') \Big]_{\t'\to\t} - \frac{1}{2} \Tr\log\S^{\tot} \nn\\
		&\quad + \frac{1}{2} \sum_{a,b}^{L,R} \int d\t_1 d\t_2 \left[ \S_{ab}^{\tot}(\t_1, \t_2) G_{ab}^{\tot}(\t_1, \t_2) - \frac{\wtd{J}^2}{q} G_{ab}^{\tot}(\t_1, \t_2)^q \right]
		\, + \, \x F_{\act} \, - \, \frac{\x \, \m_0^2}{2} \, F_{\act}^2 \, .
	\end{align}

\subsection{0D two-point function}
\label{sec:0d-2pt(2)}
Now we consider the zero-dimensional model.
As in \cite{Goto:2021wfs}, we rescale the fields by $G_{LR} \to \wtd{J}^{-2/q} G_{LR}$, $\S_{LR} \to \wtd{J}^{2/q} \S_{LR}$, $G^\s \to J_\s^{-1/q} G^\s$ and $\S^\s \to J_\s^{1/q} \S^\s$. 
Then, we have 
	\begin{align}
		S_{\eff} \, = \, - \log\S_{LR}^{\tot} \, + \, \S_{LR}^{\tot} G_{LR}^{\tot} \, - \, \frac{1}{q} (G_{LR}^{\tot} )^q \, + \, \x F_{\act} \, - \, \frac{\x \, \m_0^2}{2} \, F_{\act}^2 \, - \, \frac{2}{q} \log \wtd{J} \, ,
	\end{align}
with
	\begin{align}
		F_{\act} \, = \, \Big( \S_{LR}^{\act} - \, \l_\s \, \S_L^\s \S_R^\s \Big) G_{LR}^{\act} 
		\, + \, \sum_{a=L,R} \left( \S_a^\s G_a^\s - \frac{1}{q} (G_a^\s)^q \right) \, - \, \log\Big(1 + (\S^{\tot}_{LR})^{-1} \S_{LR}^{\act} \Big) \, ,
	\end{align}
where $\l_\s$ is defined in (\ref{eq:lambda_sigma}).
The saddle-point equations of $S_{\eff}$ are written as
	\begin{gather}
		\S_{LR}^{\tot} \, = \, \big(G_{LR}^{\tot} \big)^{q-1} \, , \qquad
		\big( \S_{LR}^{\tot} \big)^{-1} \, = \, G_{LR}^{\tot} \, + \, \frac{\x_{\eff} \, \S_{LR}^{\act}}{\S_{LR}^{\tot}(\S_{LR}^{\tot} + \S_{LR}^{\act})} \, , \label{eq:G_tot-eq} \\[2pt]
		0 \, = \, \x_{\eff} \bigg( \S_{LR}^{\act} \, - \, \l_\s \, \S_L^\s \S_R^\s \bigg) \, , \qquad
		0 \, = \, \x_{\eff} \bigg( G_{LR}^{\act} \, - \, \frac{1}{\S_{LR}^{\tot} + \S_{LR}^{\act}} \bigg) \, , \label{eq:G_act-eq} \\[2pt]
		0 \, = \, \x_{\eff} \bigg( \S_a^\s \, - \, (G_a^\s)^{q-1} \bigg) \, , \qquad
		0 \, = \, \x_{\eff} \bigg( G_L^\s \, - \, \l_\s \, \S_R^\s G_{LR}^{\act} \bigg) \, , \qquad
		0 \, = \, \x_{\eff} \bigg( G_R^\s \, - \, \l_\s \, \S_L^\s G_{LR}^{\act} \bigg) \, , \label{eq:G_sigma-eq}
	\end{gather}
where we introduced
	\begin{align}
		\x_{\eff} \, = \, \x \big(1-\m_0^2 F_{\act} \big) \, .
	\label{eq:xi_eff}
	\end{align}

There is a brach of saddle-point solutions which sets $\x_{\eff}=0$ or $\m_0^2 F_{\act} = 1$, but we can show that this branch violates the saddle-point condition (\ref{eq:N-sp-condition}) as in the one-point function case. 
In order to show this, we rewrite $\big\la Z_L Z_R \big\ra_{J,N}$ as
	\begin{align}
		\big\la Z_L Z_R \big\ra_{J,N}
		\, = \, \int dG_{LR}^{\tot} dG_{LR}^{\act} d\S_{LR}^{\tot} d\S_{LR}^{\act} \int \prod_a^{L,R} dG_a^\s d\S_a^\s \int dN \, e^{-S_N[N, G^{\tot}, G^{\act}, G^\s, \S^{\tot}, \S^{\act}, \S^\s]} \, ,
	\end{align}
with
	\begin{align}
		S_N \, = \, S_J \, + \, \frac{(N-\ol{N})^2}{2\m_0^2 \ol{N}} \, .
	\end{align}
Then, we treat $N$ as also a saddle-point variable. In this case, there is no small perturbation coupling, but we can formally write down the saddle-point equations.
For variation of $N$ leads to
	\begin{align}
		N \, = \, \ol{N} \big(1- \m_0^2 F_{\act} \big) \, .
	\end{align}
If we take the saddle-point solutions which give $\m_0^2 F_{\act}=1$, the equation forces to $N=0$.
Therefore, this branch violates the saddle-point condition (\ref{eq:N-sp-condition}).
Thus, in the following, we assume $\x_{\eff} \ne 0$.

Now let us first consider the wormhole saddles. As in \cite{Goto:2021wfs}, we define wormhole saddles by $G^\s = \S^\s =0$. Therefore, equations in (\ref{eq:G_sigma-eq}) are trivially solved.
Also if we assume $\x_{\eff} \ne 0$, from the first equation in (\ref{eq:G_act-eq}), we have $\S_{LR}^{\act}=0$.
The rest of equations are solved as
	\begin{align}
		G_{LR}^{\tot} \, = \, G_{LR}^{\act} \, = \, e^{\frac{2m \pi i}{q}} \, , \qquad \S_{LR}^{\tot} \, = \, e^{-\frac{2m \pi i}{q}} \, ,
	\label{eq:wh-saddles}
	\end{align}
with $m=1, \cdots, q$. 
The on-shell action for this wormhole saddles is given by
	\begin{align}
		S_{\textrm{WH}}^{\onshell} \, = \, 1 \, - \, \frac{1}{q} \, - \, \frac{2}{q} \, \log \wtd{J} \, + \, \frac{2m\pi i}{q} \, .
	\end{align}
Therefore, the wormhole contribution to the averaged two-point function is given by
	\begin{align}
		\big\la Z_L Z_R \big\ra_{J,N}^{\textrm{WH}}
		\, &= \, \wtd{J}^{\, \frac{2N^*}{q}} \sum_{m=1}^q e^{-N^*(1-\frac{1}{q}) - \frac{2m\pi i N^*}{q}} \nn\\
		&= \, q \, \wtd{J}^{\, \frac{2N^*}{q}} e^{-N^*(1-\frac{1}{q})} \, .
	\end{align}
Since $\wtd{J} \to 0$ when $\s \to 0$, this wormhole saddles do not contribute when the coupling $J_{i_1 \cdots i_q}$ is fixed.

Next we consider the half-wormhole saddles.
Let us start from the local fields. Borrowing the result from \cite{Goto:2021wfs}, we take half-wormhole saddles for the local fields as
	\begin{align}
		\qquad \big\{ G^\s_L \, , \, G^\s_R \, , \, \S^\s_L \, , \, \S^\s_R \big\} \, = \, \big\{1 \, , \, e^{\frac{2n \pi i}{q}} \, , \, 1 \, , \, e^{-\frac{2n\pi i}{q}} \big\} 
		\quad \textrm{or} \quad \big\{e^{\frac{2n \pi i}{q}} \, , \, 1 \, , \, e^{-\frac{2n\pi i}{q}} \, , \, 1 \big\}\, , \qquad 
	\end{align}
with $n \, = \, 1, 2, \cdots, q$.
This solution solves the first equation in (\ref{eq:G_sigma-eq}). We note that these solutions are so far exact solution for any $\s$ (or $\l_\s$). Then, the second and third equations in (\ref{eq:G_sigma-eq}) lead to 
	\begin{align}
		G^{\act}_{LR} \, = \, \l_\s^{-1} \, e^{\frac{2n\pi i}{q}}
	\end{align}
and the first equation in (\ref{eq:G_act-eq}) leads to 
	\begin{align}
		\S^{\act}_{LR} \, = \, \l_\s \, e^{-\frac{2n\pi i}{q}} \, .\label{eq:model2-HW-Sigma-act}
	\end{align}
We now use Eq.~\eqref{eq:model2-HW-Sigma-act} to simplify the second equation
in Eq.~\eqref{eq:G_tot-eq}. As $\lambda_\sigma\to\infty$,
$\Sigma_{LR}^{\rm act}$ grows in magnitude. On the branch where
$\Sigma_{LR}^{\rm tot}$ remains finite and nonzero, we therefore have
\[
\frac{\Sigma_{LR}^{\rm act}}
     {\Sigma_{LR}^{\rm tot}+\Sigma_{LR}^{\rm act}}
=
\left(1+\frac{\Sigma_{LR}^{\rm tot}}
               {\Sigma_{LR}^{\rm act}}\right)^{-1}
\longrightarrow 1 .
\]
Keeping the leading term in this ratio and using the first equation
in Eq.~\eqref{eq:G_tot-eq}, we obtain
	\begin{align}
		\S_{LR}^{\tot} \, = \, \big(G_{LR}^{\tot} \big)^{q-1} \, , \qquad
		\big( \S_{LR}^{\tot} \big)^{-1} \, = \, G_{LR}^{\tot} \, + \, \frac{\x_{\eff}}{\S_{LR}^{\tot}} \, .
	\end{align}
These equations are solved by 
	\begin{align}
		G_{LR}^{\tot} \, = \, (1- \x_{\eff})^{\frac{1}{q}} e^{\frac{2k\pi i}{q}} \, , \qquad \S_{LR}^{\tot} \, = \, (1- \x_{\eff})^{1 - \frac{1}{q}} e^{-\frac{2k\pi i}{q}} \, , \qquad (k \, = \, 1, 2, \cdots, q)
	\end{align}
Therefore, now the half-wormhole saddles are labeled by $n$ and $k$, so in total we have $q^2$ half-wormhole saddles.
This total sector is a $\x_{\eff}$-modified wormhole type saddles compared with (\ref{eq:wh-saddles}).
In this sense, the active fermions give the half-wormhole saddles, while the spectator fermions lead to wormhole type contributions. 

Now the on-shell action for these half-wormhole saddles in the $\s \to 0$ limit are computed as
	\begin{align}
		F_{\act, n-k}^{\onshell} \, &= \, 2 \left( 1 - \frac{1}{q} \right) \, - \, \log \left( \frac{\l_\s}{(1-\x_{\eff})^{1-\frac{1}{q}}} \right) \, + \, \frac{2(n-k)\pi i}{q} \, , \label{eq:F_act^on-shell} \\
		S_{\eff, \textrm{HW}, n, k}^{\onshell} \, &= \, \left( 1 - \frac{1}{q} \right) \Big(1-\x_{\eff} - \log(1-\x_{\eff}) \Big) \, - \, \frac{2}{q} \, \log \wtd{J} \, + \, \frac{2k\pi i}{q} \nn\\
		&\qquad + \, \x \, F_{\act, \textrm{HW}, n-k}^{\onshell} \, - \, \frac{\x \m_0^2}{2} \Big( F_{\act, \textrm{HW}, n-k}^{\onshell} \Big)^2 \, .
	\end{align}
At nonzero $\mu_0$, Eq.~\eqref{eq:F_act^on-shell} is implicit:
its right-hand side depends on $F_{\rm act}$ through $\xi_{\rm eff}$.
To isolate the spectator contribution, we first set $\mu_0=0$.
Then $N=\bar N$ and $\xi_{\rm eff}=\xi=\bar N/N^*$, so the
right-hand side can be evaluated directly. The active-sector action
depends on the phase labels through $n-k$. Relabeling this difference
as $n$ modulo $q$ separates the two phase sums. For $\bar N$ and
$N^*$ positive multiples of $q$ with $\bar N<N^*$, we obtain
	\begin{align}
		\big\la Z_L Z_R \big\ra_{J,N}^{\textrm{HW}}
		\, &\approx \, \wtd{J}^{\frac{2N^*}{q}} (1-\x)^{(1-\frac{1}{q})N^*} e^{-(1-\x)(1-\frac{1}{q})N^*} \sum_{k=1}^q e^{-\frac{2k \pi i N^*}{q}} \sum_{n=1}^q e^{- \ol{N} F_{\act, n}^{\onshell}} \nn\\
		&= \, 2^{-\ol{N}} q^2 \, \wtd{J}^{\frac{2(N^*-\ol{N})}{q}} J_\s^{\frac{2\ol{N}}{q}} \, (1-\x)^{(1-\frac{1}{q})(N^*-\ol{N})} \, e^{-(1-\frac{1}{q})(N^*+\ol{N})} \, .
	\end{align} 
To identify the factors in this expression, consider the $\bar N$
active fermions alone. Their scalar one-boundary amplitude is
$Z_{\bar N}^{\rm scalar}=\sqrt q\,e^{-\bar N F_\sigma/2}$,
as in Eq.~\eqref{eq:model1-scalar-Z}. Factoring out its square gives
\begin{equation}
  \langle Z_L Z_R\rangle_{J,N}^{\rm HW}
  \simeq
  (Z_{\bar N}^{\rm scalar})^2 Z_{\rm WH}^{\rm spectator}.
\end{equation}
Writing $\bar M=N^*-\bar N$ for the number of spectator fermions,
the remaining factor is
\begin{equation}
  Z_{\rm WH}^{\rm spectator}
  =
  q\,\widetilde J^{2\bar M/q}
  (1-\xi)^{(1-1/q)\bar M}
  e^{-(1-1/q)\bar M}.\label{eq:model2-spectator-WH}
\end{equation}
Since $\bar M>0$, the spectator factor in Eq.~\eqref{eq:model2-spectator-WH} vanishes as
$\sigma\to0$. At $\mu_0=0$, the half-wormhole contribution in this
limit therefore agrees with the product of the full one-boundary
amplitudes:
\begin{equation}
  \lim_{\sigma\to0}\langle Z_L Z_R\rangle_{J,N}^{\rm HW}
  = \langle Z_{N<N^*}\rangle_J^{\,2}
  = 0 .
\end{equation}
Here $N=\bar N<N^*$, and the last equality follows from
Eq.~\eqref{eq:<Z>(N<N*)}.

\section{Decorrelation Between $N_1 \ne N_2$}
\label{sec:decorrelation}
The preceding two-boundary calculation used the same $N$ on both
boundaries. We now ask how strongly observables at different $N$
are correlated when their couplings come from a common tensor discussed  in \cite{Kudler-Flam:2026nzz}.
Fluctuations shared by all $N$ would survive the average.


\subsection{Zero-dimensional SYK}
\label{sec:0d-decorrelation}
To compare partition functions at different $N$, we construct their
couplings from a common Gaussian tensor $X_A$, where $A$ is a
$q$-element subset of $\{1,\ldots,N^*\}$. Here $N^*$ bounds the
indices of the tensor. For each $N$, the partition function $Z^{(N)}$
is an integral over the first $N$ fermions, and its couplings use the
entries with $A\subset\{1,\ldots,N\}$. The entries of the common
tensor are independent standard Gaussian variables with moments
	\begin{align}
		\big\la X_A X_B \big\ra_X \, = \, \d_{AB} \, , \qquad \big\la X_A \big\ra_X \, = \, 0 \, .
	\end{align} 
Now from subsets of this master tensor $X_A$, we choose the random couplings as
	\begin{align}
		J^{(N_1)}_A \, = \, \sqrt{v_{N_1}} \, X_A \, , \qquad J^{(N_2)}_B \, = \, \sqrt{v_{N_2}} \, X_B \, , \qquad v_N \, = \, \frac{(q-1)! J^2}{N^{q-1}} \, ,
	\end{align} 
where $N_1<N^*$ and $N_2<N^*$.
If we assume nested active index sets $\{1,\ldots,N_1\}\subset\{1,\ldots,N_2\}\subset\{1,\ldots,N^*\}$, under the master disorder-averaging, these couplings obey
	\begin{align}
		\big\la J^{(N_1)}_A J^{(N_2)}_B \big\ra_X \, = \, \sqrt{v_{N_1} v_{N_2}} \, \d_{AB} \, , \qquad \big\la J^{(N_1)}_A \big\ra_X \, = \, 0 \, .
	\end{align} 
Therefore, the coupling itself does not lead to decorrelation between $N_1$ and $N_2$. 
Nevertheless, the partition function leads to the decorrelation.
This is because in the zero-dimensional SYK model, the partition function is written as \cite{Mukhametzhanov:2021nea}
	\begin{align}
		Z^{(N)} \, = \, \textrm{PF}\big( J^{(N)} \big) \, = \, \sum'_{A_1 < \cdots < A_p} \sgn(A) J_{A_1} \cdots J_{A_p} \, ,
	\end{align}
where $p=N/q\in\mathbb{N}$. In this subsection, we assume $N$ and $q$ are both even integers and $N$ is a multiple of $q$.
The prime restricts the sum to partitions of the $N$ indices into
$p=N/q$ disjoint $q$-element subsets. For $N_2>N_1$, each monomial
in $Z^{(N_2)}$ contains a tensor entry with an index greater than
$N_1$. This entry occurs only once and is absent from $Z^{(N_1)}$,
so its Gaussian average vanishes. For $N_1=N_2=N$, only pairs of
identical partitions survive. Each pair contributes $v_N^p$, and
there are $N!/[p!(q!)^p]$ such partitions. We therefore obtain\begin{align}
		\big\la Z^{(N_1)} Z^{(N_2)} \big\ra_X \, = \, \frac{N! \, v_N^p}{p! \, (q!)^p} \, \d_{N_1 N_2} \, = \, \frac{N! \, p^p \, J^{2p}}{p! \, N^N} \, \d_{N_1 N_2} \, ,
	\end{align}
where $N=N_1=N_2$.

\subsection{Brownian SYK}
\label{sec:brownian-decorrelation}
Now we discuss decorrelation in the Brownian SYK model.
Like in the zero-dimensional case, from the master random tensor $X_A(t)$, we define the couplings $J^{(N)}_A(t)$. Then, we have
	\begin{align}
		\big\la J^{(N_1)}_A(t_1) J^{(N_2)}_B(t_2) \big\ra_X \, = \, \sqrt{v_{N_1} v_{N_2}} \, \d_{AB} \, \d(t_1-t_2) \, , \qquad v_N \, = \, \frac{(q-1)! J}{N^{q-1}} \, .
	\end{align} 
Now we study the connected cross form factor
	\begin{align}
		\mathcal{C}^c_{N_1, N_2}(t) \, := \, \big\la \Tr \, U_{N_1}(t_1) \Tr \, U_{N_2}^\dagger(t_2) \big\ra_X \, - \, \big\la \Tr \, U_{N_1}(t_1) \big\ra_X \big\la \Tr \, U_{N_2}^\dagger(t_2) \big\ra_X \, ,
	\end{align}
where $t=t_1=t_2$.
Assuming $N_1 < N_2$, the Gaussian averaging of the master tensor gives the transfer Hamiltonian
	\begin{align}
		\mathcal{H}_{N_1, N_2} \, = \, \frac{1}{2} \sum_{A\in \mathcal{A}_{N_1}} \Big( \sqrt{v_{N_1}} \, \mathcal{O}_A^L \, - \, \sqrt{v_{N_2}} \, \mathcal{O}_A^R \Big)^2
		  \, + \, \frac{v_{N_2}}{2} \sum_{A\in \mathcal{A}_{N_2}\setminus \mathcal{A}_{N_1}} \big( \mathcal{O}_A^R \big)^2 \, ,
	\end{align} 
where $\mathcal{A}_N=\{A\subset\{1,\ldots,N\}:|A|=q\}$ and
	\begin{align}
		\mathcal{O}_{A} \, = \, \mathcal{O}_{i_1 \cdots i_q} \, := \, i^{q/2} \, \c_{i_1} \cdots \c_{i_q} \, .
	\end{align} 
As in \cite{Saad:2018bqo}, the transfer Hamiltonian can be written in terms of the spin representation as
	\begin{align}
		\mathcal{H}_{N_1, N_2} \, = \, \frac{v_{N_1} C_{N_1}+v_{N_2} C_{N_2}}{2^{q+1}} \, - \, \frac{\sqrt{v_{N_1}v_{N_2}}}{2^q} \sum_{i_1, \cdots i_q =1}^{N_1} \s^z_{i_1} \cdots \s^z_{i_q} \, .
	\end{align}
where $C_N=\binom{N}{q}$.
The ground states maximize every spin chain $\s^z_{i_1} \cdots \s^z_{i_q}$.
Therefore, the ground-state energy is
	\begin{align}
		E_0(N_1, N_2) \, = \, \frac{v_{N_1} C_{N_1} + v_{N_2} C_{N_2} - 2\sqrt{v_{N_1}v_{N_2}} C_{N_1}}{2^{q+1}} \, .
	\end{align} 
Now setting $N_1=N$ and $N_2=N+\d N$ and expanding in small $\d N$ leads to
	\begin{align}
		E_0(N, N+\d N) \, = \, \frac{J \d N}{2^{q+1}} \, + \, \cdots \, .
	\end{align} 
Hence, the connected cross form factor behaves as
	\begin{align}
		\mathcal{C}^c_{N_1, N_2}(t) \, \sim \, \exp \left[ - \frac{J \d N}{2^{q+1}} \, t \right] \, .
	\end{align} 
This is the Brownian SYK analogue of the decorrelation discussion in \cite{Kudler-Flam:2026nzz}.

\section{1D SYK Spectral Form Factor}
\label{sec:sff}


In this section, we investigate the spectral consequences of $N$-averaging in the one-dimensional SYK model. Motivated by the preceding analysis of the half-wormhole sector and the decorrelation between theories with different values of $N$, we ask whether averaging over $N$ at fixed microscopic disorder can reveal the smooth ramp characteristic of wormhole physics. We first examine analytically how $N$-averaging affects the saddle-point structure responsible for the linear ramp. We then investigate the spectral form factor numerically. An important question that arises when averaging spectral form factors across different values of $N$ is how to identify the corresponding time scales in different theories. In particular, we compare two prescriptions in which either the dip times or the Heisenberg times are aligned before averaging. Finally, we investigate the spectral mechanism underlying the emergence of the smooth ramp by examining the correlations between realization-dependent fluctuations at different values of $N$. We find that these fluctuations exhibit weak cross-size correlations, providing a quantitative explanation for why $N$-averaging makes the universal random-matrix behavior more visible.

\subsection{Infinite Temperature}
\label{sec:sff-inf-temp}
In this subsection, we study the infinite-temperature spectral form factor. Before disorder averaging, it is written as
	\begin{align}
		Z_L(iT) Z_R(-iT) \, = \, \int D \psi \, \exp \left[ - S_0[\psi] \, + \, i \sum_A J_A X_A[\psi] \right] \, ,
	\end{align} 
where
	\begin{align}
		S_0[\psi] \, &= \, \frac{1}{2} \sum_{a=L,R} \int_0^T dt \sum_{i=1}^N \, \psi_i^a(t) \pa_t \psi_i^a(t) \, , \\
		X_A[\psi] \, &= \, i^{q/2} \sum_{a=L,R} s_a \int_0^T dt \, \psi_A^a(t) \, ,
	\end{align} 
with
	\begin{align}
		s_L \, = \, -1 \, , \qquad s_R \, = \, (-1)^{q/2} \, .
	\end{align} 

Now we take the partially-disorder averaging of this quantity. After this we find
	\begin{align}
		\big\la Z_L(iT) Z_R(-iT) \big\ra_J \, = \, \int \prod_{a,b}^{L,R} DG_{ab} D\S_{ab} \int \prod_a^{L,R} DG_a^\s D\S_a^\s \, e^{-N S_J[G, \S, G^\s, \S^\s]}
	\end{align} 
with
	\begin{align}
		S_J \, &= \, - \frac{1}{2} \sum_{a=L,R} \int_0^T dt \Big[ \pa_t G_{aa}(t, t') \Big]_{t'\to t} - \frac{1}{2} \sum_{a=L,R} \Tr\log\S_{a,b} \nn\\
		&\quad + \frac{1}{2} \sum_{a,b}^{L,R} \int_0^T dt_1 \int_0^T dt_2 \left[  \S_{ab}(t_1, t_2) G_{ab}(t_1, t_2) - \frac{\wtd{J}^2}{q} \, s_a s_b \, G_{ab}(t_1, t_2)^q \right] \nn\\
		&\quad + \sum_{a=L,R} \int_0^T dt \left[ \S_a^\s(t) G_a^\s(t) - \frac{J_\s}{q} \, s_a \, G_a^\s(t)^q \right] 
		\, - \, \frac{1}{4} \sum_{a,b}^{L,R} \int_0^T dt_1 \int_0^T dt_2 \, \S_\s^a(t_1) G_{ab}(t_1, t_2) \S_\s^b(t_2) \, .
	\end{align}

Now we note that if we transform all fields by 
	\begin{gather}
		G_{ab}(t_1, t_2) \, \Rightarrow \, G_{ab}(t_1+\a_a, t_2+\a_b) \, , \qquad \S_{ab}(t_1, t_2) \, \Rightarrow \, \S_{ab}(t_1+\a_a, t_2+\a_b) \, , \nn\\
		G_a^\s(t) \, \Rightarrow \, G_a^\s(t+\a_a) \, , \qquad \S_a^\s(t) \, \Rightarrow \, \S_a^\s(t+\a_a) \, ,
	\end{gather}
with some constants $\a_L$ and $\a_R$, then the effective action is invariant under the two transformations by $\a_L$ and $\a_R$ independently.

Furthermore, if we set $G_a^\s=\S_a^\s=0$, then the effective action is reduced to the one for totally disorder-averaged case, used in SSS \cite{Saad:2018bqo}.
As discussed in \cite{Goto:2021wfs}, this choice of $G_a^\s=\S_a^\s=0$ is also consistent with all saddle-point equations.
Therefore, the approximate wormhole saddles used in SSS are also saddles for our effective action regardless of the value of $\s$.
As discussed in \cite{Saad:2018bqo}, the approximate wormhole saddles break the two independent time translations down to the diagonal transformation with $\a_L=\a_R$.
Therefore, the relative time difference $\D=t_L - t_R$ becomes a zero mode and its integration leads to 
	\begin{align}
		\int_0^{2T} d\D \, = \, 2T \, .
	\end{align}
Hence, as in \cite{Saad:2018bqo}, we find 
	\begin{align}
		\big\la Z_L(iT) Z_R(-iT) \big\ra_J \, \supset \, \int_0^\inf d\b_{\textrm{aux}} \, \m(\b_{\textrm{aux}}) \int_0^{2T} d\D \, = \, (\textrm const) T \, .
	\end{align} 

Now let us take $N$-averaging for this infinite-temperature spectral form factor.
This leads to
\begin{align}
		\big\la Z_L(iT) Z_R(-iT) \big\ra_{J,N} \, = \, \int \prod_{a,b}^{L,R} DG_{ab} D\S_{ab} \int \prod_a^{L,R} DG_a^\s D\S_a^\s \, e^{-\bar N S_{\eff}[G, \S, G^\s, \S^\s]}
	\end{align} 

with
	\begin{align}
		S_{\eff} \, = \, S_J \, - \, \frac{\m_0^2}{2} \, S_J^2 \, .
	\end{align}
Since $S_J$ have two independent time translation symmetries, $S_{\eff}$ also have the two independent symmetries.
Furthermore, the saddle-point equations for $S_{\eff}$ can be written as
	\begin{align}
		0 \, = \, \Big( 1 \, - \, \m_0^2 \, S_J \Big) \frac{\d S_J}{\d \Phi} \, ,
	\end{align}
where $\Phi = \{G_{ab}, \S_{ab}, G^\s_a, \S^\s_a \}$. Hence, the saddle-point solutions for $S_J$, which satisfy $\frac{\d S_J}{\d \Phi}=0$ are also saddle-point solutions for $S_{\eff}$.
Therefore, the approximate wormhole saddles used in SSS are also saddles for $S_{\eff}$.
We thus obtain 
	\begin{align}
		\big\la Z_L(iT) Z_R(-iT) \big\ra_{J,N} \, \supset \, \int_0^\inf d\b_{\textrm{aux}} \, \m(\b_{\textrm{aux}}) \int_0^{2T} d\D \, = \, (\textrm const) T \, .
        \label{eq;linear}
	\end{align} 
The averaged action retains the relative time-translation symmetry.
Integration over the corresponding zero mode gives a factor
proportional to $T$ whenever the approximate wormhole saddle
contributes. Its weight in the fixed-coupling limit remains to be
determined.

\subsection{Numerical spectral form factor under $N$-filtering at fixed disorder}
\label{sec:numerical-N-filter}

The analysis in Section~\ref{sec:sff-inf-temp} motivates a numerical investigation of the spectral form factor when the microscopic disorder is held fixed and only the number of fermions is averaged. In particular, \eqref{eq;linear} identifies a contribution proportional to the Lorentzian time $T$ from the relative-time zero mode of the wormhole saddle. Here we examine a related finite-size question: whether averaging over a single nested family of SYK Hamiltonians makes the ramp more visible than it is in the individual spectral form factors. The calculations reported below are exploratory. They test a spectral consequence of the proposed filtering mechanism, rather than directly determining the collective-field saddles or their integration contours.

\subsubsection{A nested family with one fixed disorder realization}
\label{sec:numerical-family}

We consider the ordinary, time-independent $q=4$ Majorana SYK Hamiltonian,
\begin{equation}
 H_N[X]=i^{q/2}\!\sum_{1\leq i_1<\cdots<i_q\leq N}
 J^{(N)}_{i_1\cdots i_q}\,\chi_{i_1}\cdots\chi_{i_q},
 \quad \{\chi_i,\chi_j\}=\delta_{ij},\quad q=4.
 \label{eq:num-H}
\end{equation}
We first draw one set of real standard-normal variables $X_A$, with $A=(i_1,\ldots,i_q)$ and indices bounded by $N_{\max}$, and define
\begin{equation}
 J_A^{(N)}=\sqrt{v_N}\,X_A,
 \qquad v_N=\frac{(q-1)!J^2}{N^{q-1}},\qquad A\subset\{1,\ldots,N\}.
 \label{eq:num-fixed-X}
\end{equation}
After this initial draw, $X_A$ is fixed throughout the calculation. Thus increasing $N$ adds interactions involving new fermion indices, while preserving every previously specified $X_A$. No disorder average is performed in the $N$-filtered curves. More precisely, ``fixed disorder'' refers to the dimensionless tensor $X_A$; the numerical values of $J_A^{(N)}$ retain the prescribed $N$-dependent normalization. This distinction is essential when comparing the construction with a family in which the dimensionful couplings themselves are held constant.

This realizes the all-active setting of Model~1 discussed in section \ref{sec:model1}, not the fixed-total-dimension construction of Model~2 discussed in section \ref{sec:model2}. It also does not impose the special external-coupling ansatz involving $\theta_i$ used in the analytic treatment. The relation to that treatment is therefore a comparison of spectral behavior, not an identification of the two microscopic coupling prescriptions.

We diagonalize the even fermion-parity block and use $N=14,18,22$, for which the relevant symmetry class is GUE in the classification adopted here \cite{you2017sachdev}. The corresponding dimensions are
\begin{equation}
 D_N=2^{N/2-1},\qquad (D_{14},D_{18},D_{22})=(64,256,1024).
 \label{eq:num-dimensions}
\end{equation}
The common tensor was generated at $N_{\max}=22$ with $J=1$ and \texttt{numpy.random.default\_rng(2026)}, using the lexicographic ordering of four-index combinations.\footnote{The exploratory implementation used $+\sum_A J_A^{(N)}\chi_A$ instead of the $i^{q/2}=-1$ convention in Eq.~\eqref{eq:num-H}. The uniform replacement $H_N\mapsto-H_N$ leaves every infinite-temperature auto spectral form factor reported in this subsection unchanged.}

\subsubsection{Filtering, normalization, and the choice of clock}
\label{sec:numerical-filter}

In the notation of Section~\ref{sec:average}, a finite-size implementation of the Gaussian filter is
\begin{equation}
 \big\la O_N \big\ra_{\mathcal{N}}
 =\sum_{N\in\mathcal N}p_N O_N,
 \qquad
 p_N=\frac{\exp[-(N-\bar N)^2/(2\mu^2)]}
 {\displaystyle\sum_{N'\in\mathcal N}\exp[-(N'-\bar N)^2/(2\mu^2)]}.
 \label{eq:num-filter}
\end{equation}
Here $\mathcal N$ is the set of sizes retained in a common symmetry class. The analytical prescription takes $\mu^2=\bar N\mu_0^2$. The computations below instead use equal weights on their stated finite sets, as a preliminary test of $N$-averaging. They should not be identified with a numerical test of the Gaussian filter or of its large-$\bar N$ scaling.

\begin{equation}
 Z_N(iT;X)=\operatorname{Tr}_{+}e^{-iT H_N[X]},
 \qquad K_N(T;X)=Z_N(iT;X)Z_N(-iT;X).
 \label{eq:num-sff}
\end{equation}
The parity-resolved counterpart of the unnormalized observable in Sec.~\ref{sec:sff-inf-temp} is $\mathcal F_{\mathcal N}\{K_N(T;X)\}$. For comparing different dimensions we additionally use $\mathcal K_N=K_N/D_N$. For a nondegenerate spectrum its infinite-time average is one, whereas $\mathcal K_N(0)=D_N$. This is a statement about a time average, not pointwise convergence of a single-realization curve to a constant.

The spectral form factor is characterized by several distinct
 time scales, most notably the dip time $T_{\mathrm{dip},N}$
 and the Heisenberg time $T_{H,N}$.
The former marks the crossover from the early-time decay
 to the ramp regime, while the latter characterizes the
 transition from the ramp to the plateau.
Since these characteristic time scales depend on $N$,
 a direct comparison of spectral form factors at different
 values of $N$ requires an appropriate rescaling of time.

An important subtlety is that the dip time and the
 Heisenberg time generally have different $N$ dependences.
Consequently, it is not possible to align both time scales
 simultaneously by a single rescaling of time.
This raises a natural question: which time scale should
 be aligned when averaging the spectral form factors over $N$?
In particular, we would like to investigate whether
 aligning the dip times or the Heisenberg times leads
 to a smoother $N$-averaged spectral form factor,
 with smaller erratic fluctuations.

To address this question, we introduce the following
 three prescriptions for the $N$-averaged spectral form factor:
\begin{equation}
\overline{\mathcal K}^{(a)}(u;X)
=
\sum_{N\in\mathcal N}p_N
\frac{K_N(T_N^{(a)}(u);X)}{D_N},
\qquad
\begin{cases}
T_N^{(\mathrm{raw})}(u)=u/J,\\
T_N^{(\mathrm{dip})}(u)=u\,T_{\mathrm{dip},N},\\
T_N^{(H)}(u)=u\,T_{H,N}(E_0).
\end{cases}
\label{eq:num-clocks}
\end{equation}

Here $u$ is dimensionless, and
$T_{H,N}(E_0)=2\pi\bar\rho_N(E_0)$,
where $\bar\rho_N(E_0)$ denotes the smoothed density of
energy levels at $E_0$ in the selected parity sector.
The first prescription corresponds to averaging at fixed
 physical time, while the second and third prescriptions
 align the dip times and the Heisenberg times, respectively.

We will compare these prescriptions to determine which
one more effectively suppresses the erratic fluctuations
of the individual spectral form factors and reveals
a smooth ramp-like structure.
In particular, we examine this question without
introducing any additional time averaging or smoothing
of the spectral form factor, so that a reduction of
fluctuations can be attributed to averaging over $N$.

\subsubsection{Exploratory central-window calculation}
\label{sec:numerical-window}

As an initial diagnostic, we retained the central $M=48$ eigenvalues of each parity block. Writing this set as $\mathcal B_N$, we introduced
\begin{equation}
 \delta_N^{\mathrm{win}}
 =\frac{E_{\max,\mathcal B_N}-E_{\min,\mathcal B_N}}{M-1},
 \qquad
 \epsilon_j^{(N)}=\frac{E_j^{(N)}-\bar E_{\mathcal B_N}}
 {\delta_N^{\mathrm{win}}},
 \label{eq:num-linear-rescale}
\end{equation}
and evaluated
\begin{equation}
 g_N(\tau)=\frac{1}{M^2}
 \left|\sum_{j\in\mathcal B_N}e^{-2\pi i\epsilon_j^{(N)}\tau}\right|^2,
 \qquad
 \overline g(\tau)=\frac{g_{14}(\tau)+g_{18}(\tau)+g_{22}(\tau)}{3}.
 \label{eq:num-window-sff}
\end{equation}
Thus $\tau=T\delta_N^{\mathrm{win}}/(2\pi)$, $g_N(0)=1$, and the infinite-time average is $1/M$. Equation~\eqref{eq:num-linear-rescale} is an affine rescaling by the mean spacing in the window, not a full nonlinear unfolding of the density. For $N=14$, the retained levels constitute $75\%$ of the parity-block spectrum, so the approximation of a constant density is particularly limited.

\begin{figure}[t]
 \centering
 \includegraphics[width=0.94\linewidth]{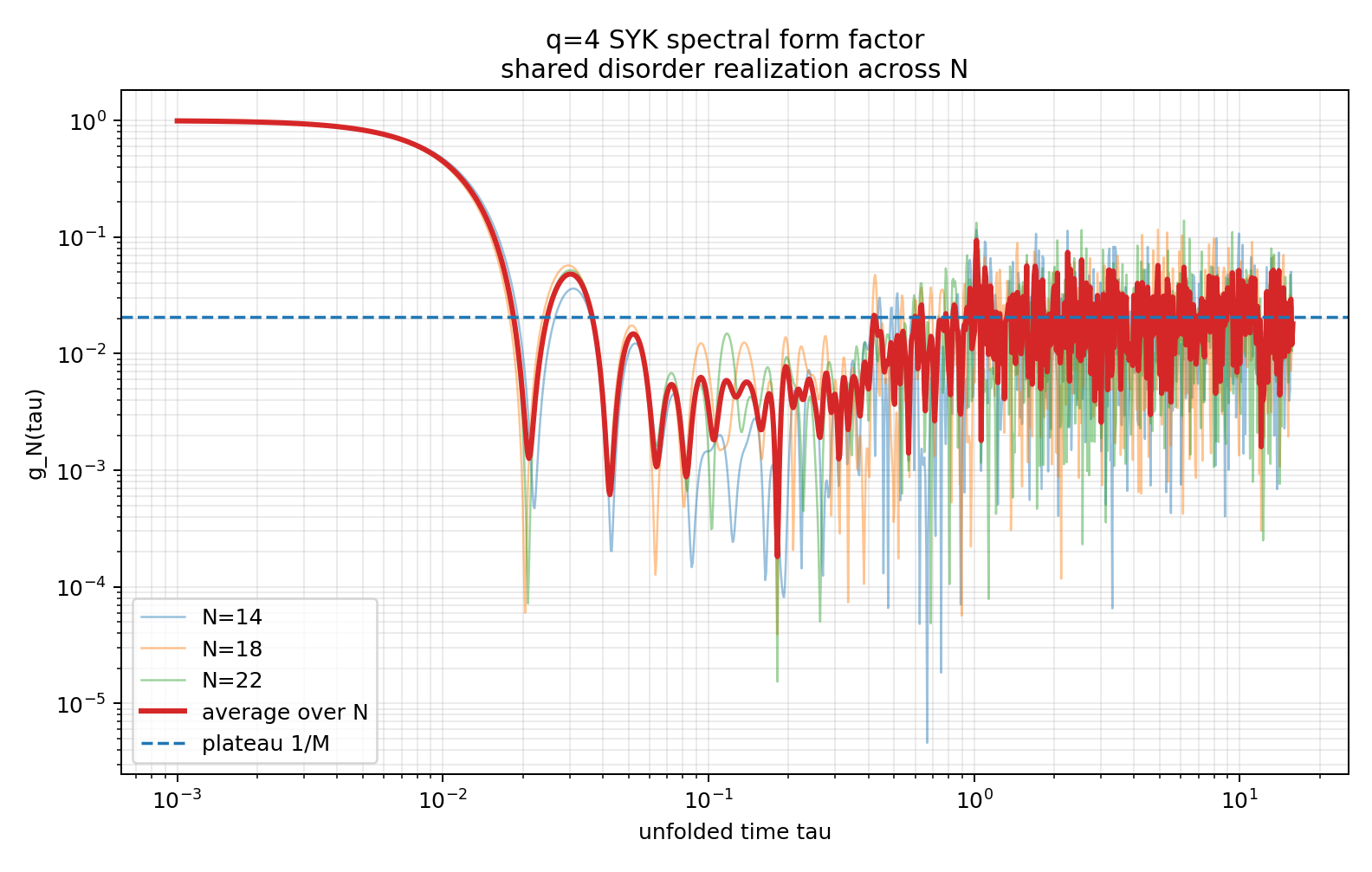}
 \caption{Exploratory central-window spectral form factors for one shared disorder tensor. Each size contributes $M=48$ central levels. The thicker curve is the equal-weight $N$-average; the dashed line is the time-average scale $1/M$. No time smoothing or coupling average is applied to these curves. The horizontal axis uses the affine mean-spacing rescaling in Eq.~\eqref{eq:num-linear-rescale}.}
 \label{fig:num-window}
\end{figure}

To quantify the change, we used the bulk-GUE ramp $g_{\mathrm{ref}}(\tau)=\tau/M$ as an approximate reference on $0.2\leq\tau\leq0.8$ and defined
\begin{equation}
 \varepsilon_{\mathrm{ref}}[g]
 =M\left[\frac{1}{L}\sum_{\tau_\ell\in[0.2,0.8]}
 \left(g(\tau_\ell)-\frac{\tau_\ell}{M}\right)^2\right]^{1/2},
 \qquad
 Q=\frac{\operatorname{median}_{N}\varepsilon_{\mathrm{ref}}[g_N]}
 {\varepsilon_{\mathrm{ref}}[\overline g]}.
 \label{eq:num-visibility}
\end{equation}
The ratio \(Q\) quantifies the improvement due to \(N\)-averaging. In particular, \(Q>1\) indicates that the \(N\)-averaged spectral form factor is closer to the reference RMT ramp than a typical individual spectral form factor, as measured by the root-mean-square deviation.

To quantify how closely the numerical spectral form factors reproduce the expected ramp, we evaluate them at a discrete set of values of the rescaled time $\tau$. The full grid contains 1200 logarithmically spaced points from $10^{-3}$ to $10^{1.2}$, of which $L=172$ lie in the comparison interval $0.2\leq\tau\leq0.8$. The logarithmic spacing allows us to resolve the behavior of the spectral form factor over a wide range of time scales, while the comparison interval is chosen to probe the ramp regime away from the early-time region and the transition to the plateau.In addition to measuring the deviation from the reference RMT ramp, we perform a least-squares fit to a linear function $g=a\tau+b$ using the same 172 points. The purpose of this fit is to examine whether the spectral form factor exhibits an approximately linear growth and whether its slope approaches the RMT prediction $a_{\mathrm{RMT}}=1/M$. The resulting quantities are shown in Table~\ref{tab:num-window}.

It is important to note that the reference ramp $g_{\mathrm{ref}}(\tau)=\tau/M$ is obtained from the universal connected two-point spectral correlations in the bulk of the spectrum. By contrast, the spectral form factor in Eq.~\eqref{eq:num-window-sff} is constructed from a finite number of energy levels within a restricted spectral window, without subtracting the disconnected contribution. Even if these energy levels were drawn from a random matrix ensemble, the ensemble-averaged spectral form factor would not necessarily coincide exactly with the linear reference curve. The deviation defined above therefore includes both realization-dependent fluctuations and systematic corrections associated with the finite spectral window. Nevertheless, it provides a useful quantitative measure of whether $N$-averaging makes the universal ramp structure more visible.

\begin{table}[t]
\centering
\begin{tabular}{lrrr}
\toprule
Curve & $a/(1/M)$ & $R^2$ & $\varepsilon_{\mathrm{ref}}$ \\
\midrule
$N=14$ & 0.374 & 0.040 & 0.356 \\
$N=18$ & 1.238 & 0.181 & 0.451 \\
$N=22$ & 1.350 & 0.317 & 0.343 \\
$N$-average & 0.987 & 0.396 & 0.211 \\
\bottomrule\\
\end{tabular}
\caption{
Central-window diagnostics for $M=48$.
The ratio $a/(1/M)$ compares the fitted slope
with the reference RMT slope.
Here $R^2$ denotes the coefficient of determination
for the least-squares linear fit
$g_{\mathrm{fit}}(\tau)=a\tau+b$,
defined as $R^2=1-\mathrm{RSS}/\mathrm{TSS}$,
where RSS and TSS are the residual and total
sums of squares, respectively.
A larger $R^2$ indicates better linearity.
These are descriptive statistics of one fixed
family, without confidence intervals.
}
\label{tab:num-window}
\end{table}

For this dataset, we obtain $Q\simeq 1.69$, indicating that the $N$-averaged spectral form factor is closer to the reference RMT ramp than a typical individual curve. Here, $R^2$ is the coefficient of determination, which measures how well the numerical data are described by a linear fit, with $R^2=1$ corresponding to a perfect fit. The value $R^2\simeq 0.396$  in Table~\ref{tab:num-window} indicates that, although the linear growth becomes more visible after averaging, considerable fluctuations still remain. The fitted slope is close to the RMT prediction, with a ratio of $0.987$. However, given the remaining fluctuations, this agreement should be regarded as qualitative evidence for the emergence of the universal ramp rather than a precise determination of its slope.

\subsubsection{Comparison of dip- and Heisenberg-aligned filtering}
\label{sec:clock-comparison}

As discussed above, the spectral form factor is characterized
by two distinct time scales: the dip time $T_{\mathrm{dip},N}$
and the Heisenberg time $T_{H,N}$. Since these scales
generally have different $N$ dependences, aligning one of
them does not necessarily align the other. It is therefore
important to determine which time normalization is more
appropriate for averaging the spectral form factors over $N$.
In particular, we would like to examine whether aligning
the dip times or the Heisenberg times leads to a smoother
$N$-averaged spectral form factor, and which prescription
more effectively reproduces the universal ramp predicted
by random matrix theory (RMT).

To investigate this question, we compare the three clock
prescriptions introduced in Eq.~\eqref{eq:num-clocks},
using the same fixed master coupling tensor and the complete
even-parity spectra for $N=14,18,22$. No coupling average
is performed.

We first determine the characteristic time scales for each
value of $N$. The local Heisenberg time is estimated as
\begin{equation}
T_{H,N}(0)=2\pi\bar\rho_N(0),
\end{equation}
where $\bar\rho_N(0)$ is obtained from a linear fit to the
cumulative level-counting function in the central quarter
of each spectrum. All energy levels are retained in the
spectral-form-factor trace.

Since the spectral form factor for a single realization
exhibits strong erratic oscillations, we introduce a
logarithmic-time smoothing only for the purpose of
identifying the dip time:
\begin{equation}
(\mathcal S_h\mathcal K_N)(T)
=
\int_{-\infty}^{\infty}
\frac{ds}{\sqrt{2\pi}h}
e^{-s^2/(2h^2)}
\mathcal K_N(Te^s),
\qquad h=0.35.
\label{eq:dip-smoothing}
\end{equation}
We define $T_{\mathrm{dip},N}$ as the position of the
minimum of this smoothed curve in the interval
$\sigma_{E,N}^{-1}\leq T\leq0.25T_{H,N}$.
We emphasize that this smoothing is used only to
determine the characteristic dip time. No time smoothing
is applied to the spectral form factors entering the
subsequent $N$-averaging calculation.

The resulting characteristic times, in units with $J=1$,
are
\begin{equation}
\begin{array}{c|ccc}
N & T_{\mathrm{dip},N} & T_{H,N}(0)
& T_{H,N}(0)/T_{\mathrm{dip},N}\\ \hline
14 & 31.64 & 343.93 & 10.87\\
18 & 36.62 & 1174.41 & 32.07\\
22 & 57.18 & 4129.73 & 72.22
\end{array}
\label{eq:clock-scales}
\end{equation}
The ratio $T_{H,N}/T_{\mathrm{dip},N}$ increases
significantly with $N$. Consequently, it is impossible
to align both the dip and Heisenberg times simultaneously
by a single rescaling of time.

For a quantitative comparison, we choose $N=18$ as a
reference and introduce a common dimensionless variable
$u$. The three clock prescriptions are then written as
\begin{equation}
\begin{aligned}
T_N^{(\mathrm{phys})}(u)
&=uT_{H,18},\\
T_N^{(\mathrm{dip})}(u)
&=uT_{H,18}
\frac{T_{\mathrm{dip},N}}{T_{\mathrm{dip},18}},\\
T_N^{(H)}(u)
&=uT_{H,N}.
\end{aligned}
\label{eq:clock-rescaling-comparison}
\end{equation}
Here the first prescription corresponds to averaging at
fixed physical time, while the second and third align the
dip and Heisenberg times, respectively. The use of
$T_{H,18}$ in the first prescription is simply a common
choice of units for the horizontal axis.

For each prescription, we calculate
\begin{equation}
\overline{\mathcal K}^{(a)}(u)
=
\sum_{N\in\mathcal N}p_N
\frac{K_N(T_N^{(a)}(u))}{D_N},
\qquad
\mathcal N=\{14,18,22\},
\label{eq:clock-averaged-sff}
\end{equation}
with equal weights $p_N=1/3$.

To quantify how closely the averaged spectral form
factor reproduces the universal RMT ramp, we introduce
a reference function based on the ideal GUE ramp.
For an individual system, the ideal normalized
ramp--plateau contribution is
\begin{equation}
g_{\mathrm{RMT},N}(T)
=
\min\left(\frac{T}{T_{H,N}},1\right).
\label{eq:individual-rmt-reference}
\end{equation}
Since different clock prescriptions correspond to
different physical times for each $N$, the corresponding
RMT reference must be transformed in the same way:
\begin{equation}
g_{\mathrm{ref}}^{(a)}(u)
=
\sum_{N\in\mathcal N}p_N
\min\left(
\frac{T_N^{(a)}(u)}{T_{H,N}},1
\right).
\label{eq:clock-matched-rmt}
\end{equation}
In particular, for the Heisenberg-aligned prescription,
the reference reduces to the universal linear ramp
\begin{equation}
g_{\mathrm{ref}}^{(H)}(u)=u,
\qquad 0<u<1.
\label{eq:heisenberg-universal-ramp}
\end{equation}

In contrast, when the dip times are aligned, the
Heisenberg times remain different. As a result, the
RMT reference is no longer a single straight line:
the smaller-$N$ systems reach their plateaus earlier
than the larger-$N$ systems. This produces a change
in slope in the clock-matched RMT reference.

We now measure the deviation of the $N$-averaged
spectral form factor from the corresponding RMT
prediction by
\begin{equation}
\epsilon^{(a)}
=
\left[
\frac{1}{\log 4}
\int_{0.2}^{0.8}\frac{du}{u}
\left|
\overline{\mathcal K}^{(a)}(u)
-
g_{\mathrm{ref}}^{(a)}(u)
\right|^2
\right]^{1/2}.
\label{eq:clock-rmt-epsilon}
\end{equation}
Importantly, the spectral form factor entering this
definition is evaluated without any time averaging
or smoothing. The integral is used only to quantify
the deviation from the RMT reference over the
specified time interval.

We also define an improvement factor
\begin{equation}
Q^{(a)}
=
\frac{
\operatorname{median}_{N\in\mathcal N}
\epsilon_N^{(a)}
}{
\epsilon^{(a)}
},
\label{eq:clock-improvement}
\end{equation}
where $\epsilon_N^{(a)}$ is the corresponding deviation
for an individual fixed-$N$ spectral form factor from
its own clock-matched RMT reference.

The numerical results are summarized below:
\begin{equation}
\begin{array}{c|cc}
\text{Clock prescription}
& \epsilon^{(a)} & Q^{(a)}\\ \hline
\text{Fixed physical time} & 0.394 & 1.61\\
\text{Dip alignment} & 0.388 & 1.64\\
\text{Heisenberg alignment} & 0.310 & 1.90
\end{array}
\label{eq:clock-rmt-results}
\end{equation}

We find that all three prescriptions improve the
agreement with the RMT reference compared with
the typical individual spectral form factor.
However, the Heisenberg-aligned prescription
gives the smallest deviation, with
$\epsilon^{(H)}\simeq0.310$, compared with
$\epsilon^{(\mathrm{dip})}\simeq0.388$.
Thus, for the finite-size family considered here,
aligning the Heisenberg times provides a better
agreement with the universal RMT ramp than
aligning the dip times.

It is important to distinguish two aspects of
this result. First, averaging over $N$ reduces
the erratic fluctuations present in individual
fixed-coupling spectral form factors. This effect
is observed for both dip and Heisenberg alignment.
Second, the Heisenberg-aligned curves exhibit
a better agreement with the overall ramp--plateau
structure predicted by RMT. The latter improvement
does not necessarily imply a stronger suppression
of the microscopic fluctuations themselves.
Indeed, a separate comparison of the rapidly
fluctuating components indicates similar reductions
under the two alignment prescriptions.

Our results therefore suggest that the Heisenberg
time provides a more natural normalization for
comparing the universal late-time spectral
correlations of SYK theories with different $N$.
At the same time, the reduction of erratic
fluctuations by $N$-averaging appears to be
less sensitive to the particular choice between
dip and Heisenberg alignment.

We emphasize that these conclusions are based
on a single fixed disorder realization and three
finite values of $N$. Furthermore, the full
spectra have not been nonlinearly unfolded, and
the ideal GUE ramp is used as a reference rather
than an exact finite-size prediction for the raw
spectral form factor. Thus, the present results
should be interpreted as evidence for improved
ramp visibility under $N$-averaging, rather than
as a demonstration of a new wormhole saddle.

\subsection[Spectral mechanism of N-filtering]{Spectral mechanism of $N$-filtering}
\label{sec:cnr-mechanism}

The preceding numerical results raise a natural question: why does averaging
spectral form factors over $N$ improve the visibility of a random-matrix-like
ramp, even when the microscopic disorder is held fixed? A possible mechanism
has two ingredients. First, the different sizes share a universal contribution
associated with correlations between nearby energy levels. Second, the
realization-dependent deviations from this contribution have weak overlap
between different sizes. An $N$-filter then retains the common component while
reducing the deviations. In this subsection we formulate this mechanism in
terms of a residual correlation matrix and test the second ingredient using
the same fixed-disorder spectra as above.

\subsubsection{Universal spectral pairs and realization-dependent residuals}
\label{sec:cnr-universal}

For a fixed master tensor $X$, the level-counting density in the even-parity
sector is
\begin{equation}
 \rho_N(E;X)=\sum_{j=1}^{D_N}\delta(E-E_j^{(N)}),
 \qquad D_N=2^{N/2-1}.
 \label{eq:cnr-density}
\end{equation}
The corresponding spectral form factor has the exact representation
\begin{equation}
 \begin{aligned}
 K_N(T;X)
 &=\sum_{j,k=1}^{D_N}e^{-iT(E_j^{(N)}-E_k^{(N)})}\\
 &=\int dE\,d\omega\,e^{-iT\omega}
 \rho_N\!\left(E+\frac{\omega}{2};X\right)
 \rho_N\!\left(E-\frac{\omega}{2};X\right).
 \end{aligned}
 \label{eq:cnr-pairs}
\end{equation}
In the locally unfolded GUE bulk limit, with unit mean level spacing, the
connected two-level correlation and its Fourier transform are
\begin{align}
 \mathcal R_{2,c}^{\mathrm{GUE}}(s)
 &=\delta(s)-\left(\frac{\sin\pi s}{\pi s}\right)^2,
 \label{eq:cnr-sine}\\
 g_{\mathrm{RMT}}(\tau)
 &=\int_{-\infty}^{\infty}ds\,e^{-2\pi i\tau s}
 \mathcal R_{2,c}^{\mathrm{GUE}}(s)
 =\min(|\tau|,1).
 \label{eq:cnr-ramp}
\end{align}
The delta function is the self-correlation of a level. Together with the
correlations of distinct levels, it gives the ramp and plateau
\cite{Cotler:2016fpe}. The relevant object is the two-level correlation,
not just the nearest-neighbor spacing distribution. Its universal form is a
statistical or suitably coarse-grained statement, not a pointwise identity
for a single spectrum. In particular, the late-time SFF of one realization
can fluctuate strongly even at large $N$ \cite{Cotler:2016fpe}.

To compare sizes on the same local spectral clock, we use
$T_{H,N}=2\pi\bar\rho_N(0)$ and write
\begin{equation}
 g_N(\tau;X):=\frac{K_N(\tau T_{H,N};X)}{D_N}
 =g_{\mathrm{RMT}}(\tau)+\delta g_N(\tau;X).
 \label{eq:cnr-decomposition}
\end{equation}
Here $g_N$ is shorthand for the full-spectrum, plateau-normalized
Heisenberg-aligned form factor, not the central-window quantity normalized
by $M^2$ in the preceding subsection. The decomposition is an exact
\emph{definition} of the residual once the reference is chosen. It is not
an exact separation of the raw spectral sum into nearby and distant pairs.
Because our numerical SFF uses the complete spectrum without nonlinear
unfolding or connected subtraction, $\delta g_N$ contains both irregular
fluctuations and systematic deviations due to the density profile,
finite-size effects, and the disconnected contribution. Thus
$g_{\mathrm{RMT}}$ is an ideal bulk benchmark rather than an exact
finite-size prediction for the raw full-spectrum SFF.

For nonnegative weights with $\sum_{N\in\mathcal N}p_N=1$, the filtered curve
obeys
\begin{equation}
 \overline g(\tau;X)
 =\sum_{N\in\mathcal N}p_Ng_N(\tau;X)
 =g_{\mathrm{RMT}}(\tau)+\sum_{N\in\mathcal N}p_N\delta g_N(\tau;X).
 \label{eq:cnr-filter}
\end{equation}
The universal reference is unchanged by the filter. Whether the filtered
curve is closer to it is determined by the overlap of the residuals.

\subsubsection{Residual overlap and the suppression identity}
\label{sec:cnr-identity}

We use the same comparison interval as in the preceding analysis,
$I=[\tau_-,\tau_+]=[0.2,0.8]$, and define the normalized logarithmic-time
inner product
\begin{equation}
 \langle f\rangle_I
 :=\frac{1}{\log(\tau_+/\tau_-)}
 \int_{\tau_-}^{\tau_+}\frac{d\tau}{\tau}\,f(\tau).
 \label{eq:cnr-measure}
\end{equation}
For two system sizes $N,M\in\mathcal N$, let
\begin{equation}
 C_{NM}:=\langle\delta g_N\delta g_M\rangle_I,
 \qquad
 r_{NM}:=\frac{C_{NM}}{\sqrt{C_{NN}C_{MM}}}.
 \label{eq:cnr-matrix}
\end{equation}
In these subscripts $M$ denotes a second fermion number, not the number of
levels in an energy window. The matrix $C$ is a real positive-semidefinite
Gram matrix of residual functions. Its diagonal entries measure the squared
residual norms, while the off-diagonal entries measure their signed overlap.
The normalized overlap satisfies $|r_{NM}|\leq1$ whenever both norms are
nonzero. Nearly identical residuals give $r_{NM}\simeq1$; residuals whose
positive and negative products cancel over $I$ give $r_{NM}\simeq0$.
Negative overlaps can provide additional cancellation under filtering.

This is an integrated correlation of two SFF residuals for one fixed tensor,
not a disorder-averaged cross form factor
$\langle Z_N(T)Z_M(T)^*\rangle_{X,c}$. A product of two SFFs contains four
spectral sums, whereas the latter observable contains two. Moreover,
$C_{NM}$ is not a mean-subtracted covariance. Defining
$b_N=\langle\delta g_N\rangle_I$ gives
\begin{equation}
 C_{NM}=V_{NM}+b_Nb_M,
 \qquad
 V_{NM}:=\langle(\delta g_N-b_N)(\delta g_M-b_M)\rangle_I.
 \label{eq:cnr-centered}
\end{equation}
This distinction matters because residuals can share a systematic bias even
when their centered fluctuations have weak overlap.

The connection to the error measure is exact:
\begin{align}
 \varepsilon_N^2
 &:=\langle[g_N-g_{\mathrm{RMT}}]^2\rangle_I=C_{NN},
 \label{eq:cnr-single-error}\\
 \varepsilon_{\mathrm{av}}^2
 &:=\langle[\overline g-g_{\mathrm{RMT}}]^2\rangle_I
 =\sum_{N,M\in\mathcal N}p_Np_MC_{NM}\nonumber\\
 &=\underbrace{\sum_Np_N^2C_{NN}}_{\text{diagonal contribution}}
 +\underbrace{\sum_{N\ne M}p_Np_MC_{NM}}_{\text{cross-size contribution}}.
 \label{eq:cnr-suppression}
\end{align}
No assumption of statistical independence is needed for this identity.
If the off-diagonal entries are negligible, the first term already predicts
the error of the filtered curve. For $m$ equally weighted sizes with
comparable diagonal entries $C_{NN}\simeq v$, it gives
\begin{equation}
 \varepsilon_{\mathrm{av}}\simeq\sqrt{\frac{v}{m}}.
 \label{eq:cnr-scaling}
\end{equation}
This is an RMS statement over the specified interval, not a claim of
pointwise convergence. The integral in Eq.~\eqref{eq:cnr-measure} defines a
scalar diagnostic; no moving-time average or convolution is applied to the
SFF curves before filtering.

\subsubsection{Numerical evidence from one fixed-disorder family}
\label{sec:cnr-results}

We use the ordinary $q=4$ SYK family with
$\mathcal N=\{14,18,22\}$, $J=1$, and one fixed master tensor generated with
seed 2026. The dimensionless tensor entries are shared across sizes with the
standard coupling normalization $J_A^{(N)}=\sqrt{6J^2/N^3}\,X_A$.
The complete even-parity spectra have dimensions $64$, $256$, and $1024$.
The local Heisenberg times, estimated from the central quarter of each
spectrum as in the preceding subsection, are
\begin{equation}
 (T_{H,14},T_{H,18},T_{H,22})
 =(343.931089,1174.409851,4129.726642).
 \label{eq:cnr-clocks}
\end{equation}
All levels remain in the trace. We evaluate the unsmoothed phase sums on
$40\,001$ logarithmically spaced points in $I$ and use trapezoidal integration
in $\log\tau$. No coupling average or spectral two-level histogram is used.
The many time-grid points are quadrature points, not independent disorder
samples.

In the order $(14,18,22)$, the residual matrices are
\begin{equation}
 C\simeq
 \begin{pmatrix}
  0.183507 & -0.034337 & -0.005492\\
 -0.034337 &  0.403387 &  0.005549\\
 -0.005492 &  0.005549 &  0.344963
 \end{pmatrix},
 \label{eq:cnr-C-numerical}
\end{equation}
\begin{equation}
 r\simeq
 \begin{pmatrix}
 1 & -0.126205 & -0.021830\\
 -0.126205 & 1 & 0.014874\\
 -0.021830 & 0.014874 & 1
 \end{pmatrix}.
 \label{eq:cnr-r-numerical}
\end{equation}
The off-diagonal overlaps are small compared with unity. The $(14,22)$ and
$(18,22)$ pairs are nearly orthogonal in this measure, while $(14,18)$ has a
modest negative overlap. Thus the shared microscopic couplings do not force
the residual functions at different sizes to oscillate coherently over the
chosen interval. The entries are small, not exactly zero; this does not establish statistical
independence or their asymptotic vanishing.

\begin{figure}[t]
 \centering
 \includegraphics[width=0.56\linewidth]{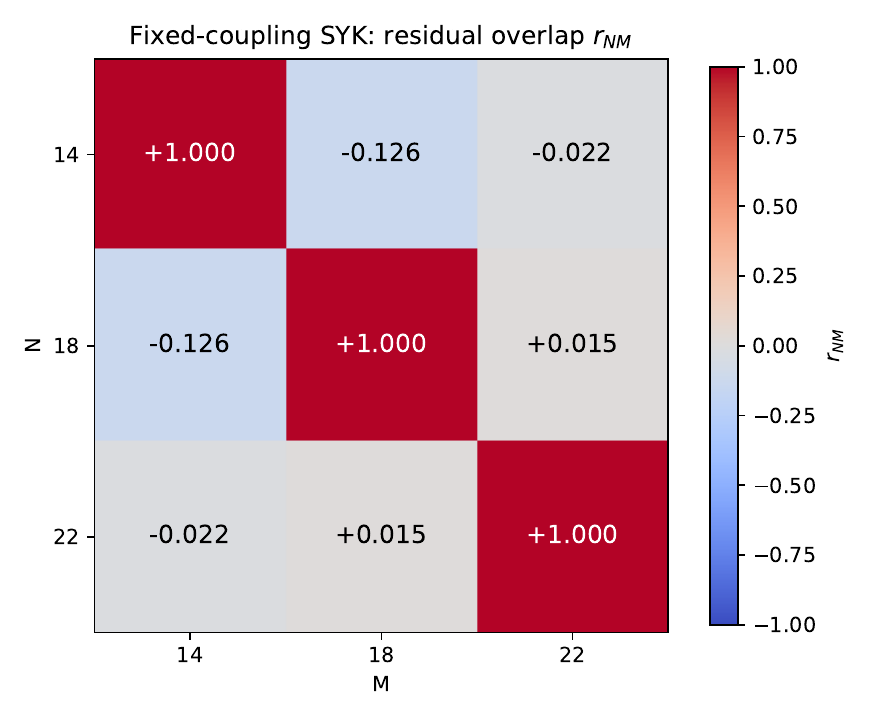}
 \caption{Normalized residual overlap $r_{NM}$ for the fixed-disorder,
 Heisenberg-aligned full-spectrum SFF. The diagonal is unity by definition.
 Off-diagonal entries are small in the logarithmic-time inner product on
 $0.2\leq\tau\leq0.8$. This is a Gram-matrix diagnostic of one deterministic
 family, not an ensemble correlation matrix estimated from independent
 disorder samples.}
 \label{fig:cnr-overlap}
\end{figure}

\begin{figure}[t]
 \centering
 \includegraphics[width=0.95\linewidth]{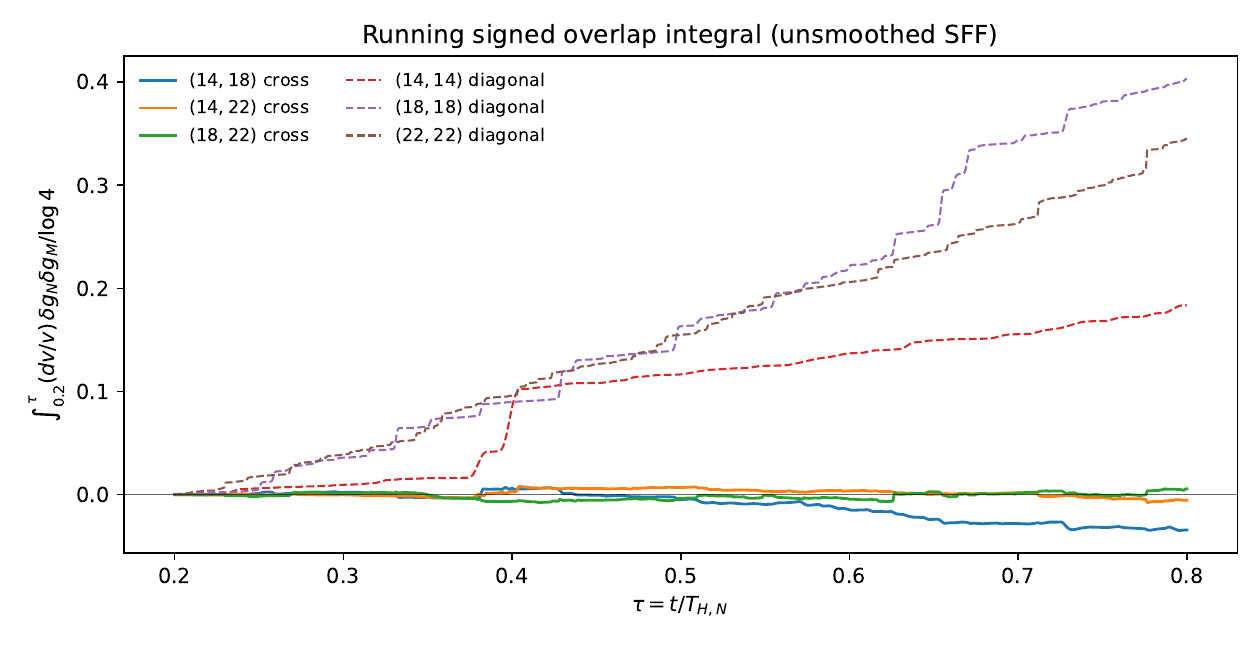}
 \caption{Cumulative residual overlaps
 $\mathcal I_{NM}(\tau)$ for the same fixed tensor. Dashed curves are diagonal
 terms, which accumulate residual power. Solid curves are off-diagonal terms,
 whose signed contributions largely cancel. The curves display integrals of
 products of raw residuals; their appearance should not be confused with
 time smoothing of the SFF itself.}
 \label{fig:cnr-cancellation}
\end{figure}

The signed cancellation is also visible in the cumulative integral
\begin{equation}
 \mathcal I_{NM}(\tau)
 :=\frac{1}{\log4}\int_{0.2}^{\tau}\frac{dv}{v}
 \delta g_N(v)\delta g_M(v),
 \qquad \mathcal I_{NM}(0.8)=C_{NM}.
 \label{eq:cnr-cumulative}
\end{equation}
For $N=M$, the integrand is nonnegative and the integral increases
monotonically. For $N\ne M$, contributions of opposite sign largely cancel,
leaving much smaller endpoint values (Fig.~\ref{fig:cnr-cancellation}).

For the equal-weight filter, Eq.~\eqref{eq:cnr-suppression} gives
\begin{equation}
 \begin{aligned}
 \varepsilon_{\mathrm{av}}^2
 &=\frac{1}{9}\sum_{N,M}C_{NM}\\
 &=\underbrace{0.1035396071}_{\text{diagonal}}
   \underbrace{-0.0076179687}_{\text{off-diagonal}}\\
 &=0.0959216384,
 \qquad \varepsilon_{\mathrm{av}}=0.3097121865.
 \end{aligned}
 \label{eq:cnr-error-budget}
\end{equation}
The individual errors are approximately $0.42838$, $0.63513$, and $0.58734$.
Discarding all off-diagonal terms would instead give
\begin{equation}
 \varepsilon_{\mathrm{diag}}
 :=\left(\frac{\operatorname{Tr}C}{9}\right)^{1/2}
 =0.3217757094.
 \label{eq:cnr-diagonal-prediction}
\end{equation}
The diagonal-only estimate is close to the measured error. Most of the
reduction therefore follows from combining residual functions with weak
cross-size overlap; the negative sum of off-diagonal entries yields a
further reduction. Direct integration of the averaged residual reproduces
Eq.~\eqref{eq:cnr-error-budget}, providing a check of the numerical
implementation. Halving the number of grid intervals changes every entry
of the Heisenberg-aligned $C$ matrix by less than $1.8\times10^{-7}$; this is
a quadrature check, not a statistical uncertainty estimate.

As a clock-dependence check, we repeat the calculation using a common
variable $u$ anchored to the $N=18$ Heisenberg time:
\begin{equation}
 \begin{aligned}
 T_N^{(\mathrm{phys})}(u)&=uT_{H,18},\\
 T_N^{(\mathrm{dip})}(u)&=uT_{H,18}
 \frac{T_{\mathrm{dip},N}}{T_{\mathrm{dip},18}},\\
 T_N^{(H)}(u)&=uT_{H,N}.
 \end{aligned}
 \label{eq:cnr-other-clocks}
\end{equation}
Here $T_{\mathrm{dip},N}=(31.639913,36.617067,57.179044)$ in the same order.
For each clock we subtract its own reference
$g_{\mathrm{ref},N}^{(a)}(u)=\min(T_N^{(a)}(u)/T_{H,N},1)$ before forming
$C^{(a)}$. The results in Table~\ref{tab:cnr-clocks} show small off-diagonal
overlaps for all three prescriptions. The definition of the dip clock uses
the operationally smoothed dip estimate described above; the SFFs entering
this table remain unsmoothed.

The matrix analysis presented here provides a direct spectral explanation of the observed
improvement under $N$-filtering. A common RMT-shaped component is preserved
by the normalized weights, whereas the measured residuals have little
cross-size coherence in the chosen time inner product. Their weighted sum
therefore has a smaller residual norm. The additional suppression from
negative off-diagonal entries is modest: the approximately diagonal
correlation matrix already accounts for most of the effect.

\begin{table}[tbp]
 \centering
 \begin{tabular}{lrrrr}
 \toprule
 Clock & $r_{14,18}$ & $r_{14,22}$ & $r_{18,22}$ & $\varepsilon_{\mathrm{av}}$\\
 \midrule
 Fixed physical time & $+0.0483$ & $-0.0817$ & $-0.0595$ & $0.3935$\\
 Dip alignment       & $-0.0763$ & $+0.0560$ & $+0.0877$ & $0.3877$\\
 Heisenberg alignment & $-0.1262$ & $-0.0218$ & $+0.0149$ & $0.3097$\\
 \bottomrule
 \end{tabular}
 \caption{Cross-size residual overlaps and the error of the equal-weight
 average, evaluated on $0.2\leq u\leq0.8$ with the corresponding clock-matched
 references. Each row uses one fixed master tensor and raw SFFs without time
 smoothing. Different clocks sample different physical-time intervals for
 each size. These are descriptive values, without confidence intervals.}
 \label{tab:cnr-clocks}
\end{table}

\section{Conclusions and Discussions}
\label{sec:conclusions}
In this work, we investigated averaging over $N$ as a mechanism for obtaining wormhole-type connected contributions in families of SYK models. We used a Gaussian distribution centered at large $\ol{N}$ for the analytical calculations and examined finite-size filtering numerically for a fixed microscopic coupling tensor. We considered both a varying total number of fermions and a varying number of active fermions within a system of fixed total size. These constructions emphasize that specifying how theories at different $N$ are related is an essential part of the averaging prescription.

The zero-dimensional analysis makes explicit how $N$-averaging modifies the weights of existing saddle contributions. In Model 1, the half-wormhole sector produces a non-factorizing contribution because the two boundary amplitudes depend on the same fluctuating $N$. With consistent normalization, this contribution is precisely the covariance induced by the common average and vanishes as the filter width goes to zero. This provides a concrete sense in which half-wormhole contributions acquire a wormhole-like character. Model 2 additionally distinguishes this effect from correlations carried by the spectator sector, whose behavior depends on the residual disorder. The two constructions therefore illustrate the dependence of the result on the chosen family of theories.

Our cross-size calculations provide a complementary perspective. Zero-dimensional partition functions of different sizes are orthogonal under the common Gaussian disorder measure, while the connected cross form factor in Brownian SYK decays at late times with a rate controlled by the size mismatch. These examples show that observables constructed from shared couplings can decorrelate. Such results do not, however, establish statistical independence or directly prove suppression of spectral-form-factor fluctuations in the ordinary time-independent model.

For one-dimensional SYK, our numerical study demonstrates that equal-weight averaging of spectral form factors across several sizes can improve the visibility of the dip–ramp–plateau structure without resampling the coupling tensor. The residual-overlap matrix gives a quantitative explanation: deviations from a common reference curve have weak cross-size overlap, allowing their weighted sum to have a smaller norm. The choice of clock is also consequential, since aligning dip times and aligning Heisenberg times compare different physical regimes. The present evidence concerns one tensor and three sizes, and does not yet establish a controlled large-$N$ limit. The collective-field saddle analysis suggests a connection to a ramp contribution, but identifying the numerical cancellation with a specific reorganization of gravitational saddles requires further work.

The comparison with Marolf–Maxfield ensembles offers a related interpretation of the shared averaging variable. Our construction provides an auxiliary Hilbert-space representation of the size ensemble, while the distribution over $N$ remains an input. Deriving this distribution from gravity and identifying an associated gravitational state are separate questions left open by our analysis.

One distinction between Gaussian N-averaging and Mellin averaging is that Gaussian averaging generally modifies the coefficients of an existing 1/N expansion. Even a smooth observable receives width-dependent corrections, which mix different orders in the expansion. This contrasts with the Mellin averaging proposed by Kudler-Flam and Witten \cite{Kudler-Flam:2026nzz}, which preserves the coefficients of an existing asymptotic series under its analyticity assumptions. Our prescription therefore does not recover the original perturbative expansion coefficient by coefficient. Our main focus has instead been the emergence of wormhole-type connected contributions and the suppression of erratic fluctuations after $N$-averaging. Establishing these features should be distinguished from reproducing the full perturbative data associated with a gravitational saddle. Understanding whether the present construction can be related to a coefficient-preserving filter is an important direction for future study.

A further structural question concerns the compatibility of partial disorder averaging and $N$-averaging. For a finite family and a consistently defined joint probability measure, the exact linear averages commute under standard integrability conditions. What remains unclear is whether their order can be exchanged within our collective-field and large-$N$ approximations, including the limit in which the disorder is fully fixed. In zero dimensions, finite Grassmann integrals make a direct comparison comparatively tractable, so this issue may be resolved algebraically. In ordinary one-dimensional SYK, the time dependence, integration contours, and additional late-time limit make uniform control more demanding. In particular, a saddle present at nonzero disorder width need not give a uniform contribution as that width vanishes. Establishing equivalence requires matching the coupling families and controlling the relevant limits and approximations.

Several extensions would sharpen this picture. Larger families, additional fixed tensors, and systematic variation of the filter width would test the robustness and scaling of the observed suppression. Spectral comparisons should also account for the energy dependence of the density of states and specify the clock before averaging. Analytically, controlling the allowed discrete sizes and endpoint contributions would clarify the regime of validity of the Gaussian approximation. Together, these developments could establish more precisely which wormhole-type correlations follow from averaging over the size of a theory and which depend on additional assumptions about disorder and spectral statistics.

\section*{Acknowledgements}

We are grateful to Tadashi Takayanagi and Seiji Terashima for useful discussion.
The work of K.G. was supported by JSPS KAKENHI Grant No. 24K17048 and 22J00663.
The work of KS is supported by JSPS KAKENHI Grant No.~23K13105. T.U was also supported in part by MEXT KAKENHI Grant Number JP25K00997 and 25K07289.
We acknowledge OpenAI’s ChatGPT for assistance with calculations, numerical evaluations, manuscript editing, and literature searches.
All AI-assisted calculations, statements, and references were independently reviewed and verified by the authors, who take full responsibility for the content of the manuscript.

\appendix
\section{Relation to the Coleman mechanism and Marolf--Maxfield}
\label{app:coleman-mm}

In this appendix we clarify two complementary motivations for the
$N$-average used in the main text.  The first is the
Coleman--Giddings--Strominger mechanism, in which a common global
variable rewrites a wormhole-induced bilocal interaction.  The second
is the Marolf--Maxfield description of baby-universe sectors, in which
multi-boundary amplitudes are moments of a probability distribution over
simultaneous eigenstates of boundary-creating operators.  We also
explain a more specific relation between the simple topological model
of Ref.~\cite{Marolf:2020xie} and the size of the SYK Hilbert space.
These comparisons are useful, but they should be kept logically
separate: the Gaussian distribution $P(N)$ used in the main text is an
input of our construction and is not derived from a gravitational path
integral.

\subsection{Coleman Gaussian structure and the half-wormhole sector}
\label{app:coleman-half-wormhole}

In the Coleman--Giddings--Strominger description
\cite{Coleman1988RedHerrings,GiddingsStrominger1988Couplings}, small
Euclidean wormholes generate an effective interaction of the schematic
form
\begin{align}
\Delta I_{\rm WH}
&=
-\frac{\Delta}{2}B^2,
\end{align}
where $B$ denotes an operator integrated over the parent universe.
Concrete Euclidean wormhole solutions realizing this picture were
constructed, for example, in axion gravity
\cite{GiddingsStrominger1988Axion}.  The quadratic term can be rewritten
by introducing a spacetime-independent variable $\alpha$,
\begin{align}
\exp\left[\frac{\Delta}{2}B^2\right]
&=
\int \frac{d\alpha}{\sqrt{2\pi\Delta}}
\exp\left[-\frac{\alpha^2}{2\Delta}+\alpha B\right].
\label{eq:app-Coleman-HS}
\end{align}
If the original action contains a coupling $\lambda B$, then at fixed
$\alpha$ the effective coupling is shifted as
\begin{align}
\lambda
&\longrightarrow
\lambda-\alpha.
\end{align}
Thus a fixed $\alpha$ specifies fixed effective couplings, whereas an
average over the same global variable $\alpha$ correlates otherwise
disconnected components.

The Gaussian $N$-average in the main text has exactly the same
one-dimensional Hubbard--Stratonovich structure.  Define
\begin{align}
\alpha_C
&:=
-(N-\bar N),
\end{align}
so that $N=\bar N-\alpha_C$.  For any $N$-independent quantity $B$,
\begin{align}
\left\langle e^{-NB}\right\rangle_N
&=
\int \frac{d\alpha_C}{\sqrt{2\pi\mu^2}}
\exp\left[-\frac{\alpha_C^2}{2\mu^2}\right]
\exp\left[-(\bar N-\alpha_C)B\right]
\nonumber\\
&=
\exp\left[-\bar N B+\frac{\mu^2}{2}B^2\right].
\label{eq:app-N-HS}
\end{align}
At this purely algebraic level, the correspondence is
\begin{align}
\lambda
&\longleftrightarrow
\bar N,
&
\alpha
&\longleftrightarrow
\alpha_C=-(N-\bar N),
&
\Delta
&\longleftrightarrow
\mu^2.
\end{align}
The quantity that plays the role of $B$ depends on the sector under
consideration.  In the zero-dimensional half-wormhole saddle it is the
on-shell exponent $F_\sigma$.

To make the factorization structure explicit, write the fixed-$N$
one-sided amplitudes as
\begin{align}
Z_a^{\rm HW}(N)
&=
A_a e^{-N F_a},
\qquad a=L,R,
\end{align}
with
\begin{align}
A_LA_R
&=
q,
&
F_L+F_R
&=
F_\sigma.
\end{align}
For the symmetric scalar sector used in the main text,
$F_L=F_R=F_\sigma/2$.  At fixed $N$ the two-sided half-wormhole
contribution factorizes,
\begin{align}
Z_{LR}^{\rm HW}(N)
&\simeq
Z_L^{\rm HW}(N)Z_R^{\rm HW}(N)
=
q e^{-N F_\sigma}.
\label{eq:app-fixedN-factorization}
\end{align}
After averaging the two sides over the same fluctuating $N$, one finds
\begin{align}
\left\langle Z_LZ_R\right\rangle_N^{\rm HW}
&\simeq
q\exp\left[
-\bar N(F_L+F_R)
+\frac{\mu^2}{2}(F_L+F_R)^2
\right],
\label{eq:app-HW-two-boundary}
\\
\left\langle Z_L\right\rangle_N
\left\langle Z_R\right\rangle_N
&=
q\exp\left[
-\bar N(F_L+F_R)
+\frac{\mu^2}{2}\left(F_L^2+F_R^2\right)
\right].
\label{eq:app-HW-product}
\end{align}
Their difference is therefore
\begin{align}
C_N^{\rm HW}
&:=
\left\langle Z_LZ_R\right\rangle_N^{\rm HW}
-
\left\langle Z_L\right\rangle_N
\left\langle Z_R\right\rangle_N
\nonumber\\
&=
q\exp\left[
-\bar N(F_L+F_R)
+\frac{\mu^2}{2}\left(F_L^2+F_R^2\right)
\right]
\left(
e^{\mu^2F_LF_R}-1
\right).
\label{eq:app-HW-covariance-general}
\end{align}
For $F_L=F_R=F_\sigma/2$, this becomes
\begin{align}
C_N^{\rm HW}
&=
q e^{-\bar N F_\sigma}
\left[
e^{\mu^2F_\sigma^2/2}
-
e^{\mu^2F_\sigma^2/4}
\right].
\label{eq:app-HW-covariance-symmetric}
\end{align}
The cross term $\mu^2F_LF_R$ is precisely the contribution generated
because the two sides couple to the same global variable $\alpha_C$.
This is the direct analogue of the Coleman representation in
Eq.~\eqref{eq:app-Coleman-HS}.  The half-wormhole gives the one-sided
building block, while the common $N$-average correlates the left and
right sectors.

\subsection{Marolf--Maxfield sectors and the auxiliary $N$ representation}
\label{app:mm-alpha-N}

The Marolf--Maxfield construction gives a complementary interpretation
in terms of baby-universe sectors \cite{Marolf:2020xie}.  Boundary
creating operators commute and can be simultaneously diagonalized,
\begin{align}
\widehat Z[b]|\alpha\rangle
&=
Z_\alpha[b]|\alpha\rangle.
\label{eq:app-MM-alpha}
\end{align}
Writing the Hartle--Hawking state as
\begin{align}
|{\rm HH}\rangle
&=
\sum_\alpha C_\alpha|\alpha\rangle,
&
\mathcal N_0
&:=
\langle {\rm HH}|{\rm HH}\rangle,
\end{align}
the probability of the sector $\alpha$ is
\begin{align}
p_\alpha
&=
\frac{|C_\alpha|^2}{\mathcal N_0}.
\end{align}
The normalized multi-boundary amplitudes are therefore
\begin{align}
\mathcal M_n^{(\alpha)}[b_1,\ldots,b_n]
&=
\frac{
\langle {\rm HH}|
\widehat Z[b_1]\cdots\widehat Z[b_n]
|{\rm HH}\rangle
}{\mathcal N_0}
\nonumber\\
&=
\sum_\alpha p_\alpha
Z_\alpha[b_1]\cdots Z_\alpha[b_n].
\label{eq:app-MM-moments}
\end{align}
In particular, at fixed $\alpha$ the boundary-creating operators
factorize, while the Hartle--Hawking expectation value contains the
covariance associated with averaging over a common $\alpha$ sector.

The $N$-averaged SYK construction admits an auxiliary representation of
exactly the same algebraic form.  In the continuous approximation used
in the main text, introduce generalized states satisfying
\begin{align}
\langle N|N'\rangle
&=
\delta(N-N'),
&
\widehat Z[b]|N\rangle
&=
Z_N[b]|N\rangle.
\label{eq:app-N-basis}
\end{align}
For a discrete physical $N$-lattice, the integral and Dirac delta in
this discussion are replaced by a sum and a Kronecker delta.  Define
\begin{align}
|\Omega_P\rangle
&:=
\int dN\,\sqrt{P(N)}\,|N\rangle.
\label{eq:app-OmegaP}
\end{align}
Then
\begin{align}
\langle\Omega_P|\Omega_P\rangle
&=
1,
\end{align}
and
\begin{align}
\langle\Omega_P|
\widehat Z[b_1]\cdots\widehat Z[b_n]
|\Omega_P\rangle
&=
\int dN\,P(N)
Z_N[b_1]\cdots Z_N[b_n].
\label{eq:app-N-moments}
\end{align}
Thus the $N$-averaged multi-boundary quantities have the same form as
Eq.~\eqref{eq:app-MM-moments}.  Equation~\eqref{eq:app-N-moments} is an
auxiliary Hilbert-space representation of the ensemble; it does not by
itself show that $|\Omega_P\rangle$ is a gravitational Hartle--Hawking
state or that the $N$ basis is the physical baby-universe $\alpha$
basis.

This distinction is important because the Marolf--Maxfield label
$\alpha$ is, in general, a complete simultaneous-eigenvalue label for
all commuting boundary-creating operators.  A conservative possibility
in the present model is therefore
\begin{align}
\alpha_{\rm full}
&=
(N,\eta),
\end{align}
where $\eta$ denotes additional microscopic or sector data that remain
unfixed at fixed $N$.  In this sense $N$ should be regarded, at most, as
a candidate coarse coordinate on the full $\alpha$ space.

\subsection{Poisson-distributed Hilbert-space dimension in the topological model}
\label{app:mm-poisson-N}

There is a second, more specific, connection between the simple
topological model of Ref.~\cite{Marolf:2020xie} and an average over the
size of a boundary theory.  In that model, the eigenvalue $d$ of the
basic boundary operator is a non-negative integer and is interpreted as
the dimension of the corresponding asymptotic boundary Hilbert space.
After normalization by the no-boundary amplitude, the generating
function takes the Poisson form
\begin{align}
\left\langle e^{u d}\right\rangle_{\rm MM}
&=
\exp\left[\lambda\left(e^u-1\right)\right]
\nonumber\\
&=
\sum_{d=0}^{\infty}
\left(
e^{-\lambda}\frac{\lambda^d}{d!}
\right)e^{ud}.
\label{eq:app-MM-Poisson-generating}
\end{align}
Hence
\begin{align}
P_{\rm MM}(d)
&=
e^{-\lambda}\frac{\lambda^d}{d!},
&
\langle d\rangle
&=
\lambda,
&
\operatorname{Var}(d)
&=
\lambda.
\label{eq:app-MM-Poisson}
\end{align}
The point is not that a Poisson law is imposed by hand: in this simple
topological model it is generated by the gravitational sum over
connected components and topologies.  For $\lambda\gg1$, the central
part of Eq.~\eqref{eq:app-MM-Poisson} approaches
\begin{align}
P_{\rm MM}(d)
&\simeq
\frac{1}{\sqrt{2\pi\lambda}}
\exp\left[-\frac{(d-\lambda)^2}{2\lambda}\right].
\label{eq:app-MM-Poisson-Gaussian}
\end{align}

For the full Hilbert space of $N$ Majorana fermions in SYK,
\begin{align}
D_N
&=
2^{N/2}.
\label{eq:app-SYK-dimension}
\end{align}
It is therefore natural to compare the MM dimension variable with the
SYK Hilbert-space dimension,
\begin{align}
d
&\longleftrightarrow
D_N=2^{N/2},
\label{eq:app-dimension-dictionary}
\end{align}
rather than to identify $d$ directly with $N$.  Introduce
\begin{align}
a
&:=
\frac{\log 2}{2},
\qquad
D_N=e^{aN}.
\end{align}
If the center of the MM distribution is matched to the Hilbert-space
dimension at $N=N_c$, then
\begin{align}
\lambda
&=
e^{aN_c}
=
2^{N_c/2},
\qquad
N_c
=
\frac{2}{\log 2}\log\lambda.
\label{eq:app-lambda-Nc}
\end{align}
Thus large $N_c$ corresponds to an exponentially large mean $\lambda$,
precisely the regime in which the Poisson distribution has a sharply
Gaussian central region.

As a smooth large-$d$ comparison, let $N=N_c+\delta N$.  Near the peak,
\begin{align}
d-\lambda
&=
\lambda\left(e^{a\delta N}-1\right)
\simeq
a\lambda\,\delta N.
\end{align}
Including the change of variables $d=e^{aN}$ changes the peak only at
subleading order in $1/\lambda$.  To leading order, the induced central
distribution in the logarithmic size variable $N$ is therefore
\begin{align}
P_{\rm MM\to N}(N)
&\propto
\exp\left[
-\frac{a^2\lambda}{2}(N-N_c)^2
\right],
\label{eq:app-MM-induced-N-Gaussian}
\end{align}
with
\begin{align}
\operatorname{Var}_{\rm MM\to N}(N)
&\simeq
\frac{1}{a^2\lambda}
=
\frac{4}{(\log2)^2\lambda}
=
\frac{4}{(\log2)^2}
2^{-N_c/2}.
\label{eq:app-MM-induced-width}
\end{align}
This gives a concrete sense in which a Gaussian distribution for a
logarithmic measure of Hilbert-space size can arise naturally from the
MM topological model at large dimension.

However, Eq.~\eqref{eq:app-MM-induced-N-Gaussian} should not be confused
with a derivation of the Gaussian filter used in the main text.  There
are two important differences.  First, physical even-$N$ SYK theories
sample only
\begin{align}
D_N
&=
1,2,4,8,\ldots,
\end{align}
whereas the MM variable $d$ runs over all non-negative integers.  The
smooth transformation from $d$ to $N$ is therefore a local continuum
comparison near large $d$, not an exact pullback of the Poisson measure
to the physical SYK $N$-lattice.  Second, the width in
Eq.~\eqref{eq:app-MM-induced-width} becomes exponentially small at large
$N_c$, whereas the Gaussian average adopted in the main text has
\begin{align}
\mu^2
&=
\bar N\mu_0^2,
\qquad
\mu_0=\mathcal O(1).
\label{eq:app-draft-width}
\end{align}
Thus the MM model motivates the idea that the size of the boundary
Hilbert space can itself be distributed, and explains why a Gaussian
central approximation can naturally appear at large dimension, but it
does not reproduce the particular large-$N$ width assumed in our SYK
construction.

The Coleman and Marolf--Maxfield comparisons capture two different aspects of the $N$ average. The Coleman analogy concerns the Gaussian shared variable
\begin{align}
\alpha_C=-(N-\bar N),
\end{align}
whose integration produces correlations between boundaries, whereas the Marolf--Maxfield analogy concerns the interpretation of the average as a sum over sectors. These analogies should not be identified too literally: $\alpha_C$, the microscopic fermion number $N$, and a complete baby-universe sector label $\alpha_{\rm full}$ are conceptually distinct objects.

Model 1 provides the more direct analogy with a fluctuating Hilbert-space dimension, since $\dim\mathcal H_N=2^{N/2}$ changes with $N$, while in Model 2 the total Hilbert space is fixed. In either case, our construction does not establish that the chosen distribution $P(N)$ is a gravity-derived Hartle--Hawking measure or that $N$ itself constitutes a complete physical baby-universe $\alpha$ label.

\section{Discrete Distribution}
\label{app:discrete}
In this appendix, we discuss that a discrete distribution for $N$ can be approximated by the continuous distribution in (\ref{eq:F_N}) in an appropriate limit up to exponentially small corrections.
Since $N$ is an integer, it is more appropriate to introduce a discrete version of averaging by
	\begin{align}
		\big\la X(N) \big\ra_N^{\textrm{disc}} \, := \, \sum_{N \in \mathbb{Z}} \, P_{\textrm{disc}}(N) X(N) \, ,
	\end{align}
with a discrete probability distribution
	\begin{align}
		P_{\textrm{disc}}(N) \, = \, \frac{1}{\mathcal{N}_{\ol{N}, \m}} \, \exp\left[ - \frac{(N-\ol{N})^2}{2\m^2} \right] \, ,
	\end{align}
where the normalization is given by
	\begin{align}
		\mathcal{N}_{\ol{N}, \m} \, = \, \sum_{N \in \mathbb{Z}} \, \exp\left[ - \frac{(N-\ol{N})^2}{2\m^2} \right] \, .
	\end{align}
Now the Poisson summation formula gives
	\begin{align}
		\mathcal{N}_{\ol{N}, \m} \, = \, \sqrt{2\pi \m^2} \, \sum_{k \in \mathbb{Z}} \, \exp\Big[ - 2\pi^2 \m^2 k^2 \Big] \exp\Big[ 2\pi i k \ol{N} \Big] \, .
	\end{align}
Therefore, if we assume 
	\begin{align}
		\m \, \gg \, 1 \, ,
	\end{align}
the discrete normalization is
	\begin{align}
		\mathcal{N}_{\ol{N}, \m} \, = \, \sqrt{2\pi \m^2} \, \left[ 1 \, + \, \mathcal{O}\big(e^{-2\pi^2 \m^2}\big) \right] \, .
	\end{align}
Hence, the discrete Gaussian really becomes the continuous Gaussian, up to corrections that are exponentially small in $\m$. For a lattice with spacing $h$, the condition
$\mu\gg 1$ is replaced by $\mu\gg h$.
In the saddle summation of Model 1, we take $h=q$.
As in Sec.~\ref{sec:average}, we take $\mu^2=\bar N\mu_0^2$ with $\mu_0$ fixed
and nonzero as $\bar N\to\infty$. Hence $\mu\gg1$ at sufficiently
large $\bar N$.

Let us also consider the last equation in (\ref{eq:F(e^{-NS})}). The discrete version of that equation can be written as
	\begin{align}
		\big\la e^{-NS} \big\ra_N^{\textrm{disc}} \, = \, \frac{\sum_{N \in \mathbb{Z}} \exp[-\frac{(N-\ol{N}+\m^2 S)^2}{2\m^2}]}{\sum_{N \in \mathbb{Z}} \exp[-\frac{(N-\ol{N})^2}{2\m^2}]} \, e^{- \ol{N} S + \frac{\m^2}{2} S^2} \, .
	\end{align}
Then, the ratio of the normalization factor is $1 + \mathcal{O}\big(e^{-2\pi^2 \m^2}\big)$, so the discrete averaging gives
	\begin{align}
		\big\la e^{-NS} \big\ra_N^{\textrm{disc}} \, = \, \left( 1 \, + \, \mathcal{O}\big(e^{-2\pi^2 \m^2}\big) \right) e^{- \ol{N} S + \frac{\m^2}{2} S^2} \, .
	\end{align}
Hence, the last equation in (\ref{eq:F(e^{-NS})}) is also correct up to corrections that are exponentially small in $\m$.

\section{Maldacena-Qi couplings}
\label{app:maldacena-qi}
In this appendix, we also discuss the emergence of wormhole-like correlations by introducing explicit Maldacena-Qi couplings \cite{Maldacena:2018lmt} for the model 1 and 2 discussed in the main text.

\subsection{Model 1}
In this subsection, we consider the Maldacena-Qi coupling \cite{Maldacena:2018lmt} in the model 1 discussed in section~\ref{sec:model1}.
For the two-point function, we introduce a coupling between the left and right fermions as
	\begin{align}
		S_{\textrm{int}} \, = \, \g \, \sum_{i=1}^N \c_i^L \c_i^R \, .
	\end{align}
Then, after the partially disorder-averaging of the coupling $J_{i_1 \cdots i_q}$, we have
	\begin{align}
		S_{J, \hat{\g}} \, = \, S_J \, + \, \hat{\g} \, G_{LR} \, , \qquad \left(\hat{\g} \, := \, \g \, \wtd{J}^{-\frac{2}{q}} \right) 
	\end{align}
where $S_J$ is given by (\ref{eq:S_J-model1}).
Therefore, after the $N$-averaging, we find 
	\begin{align}
		S_{\eff, \hat{\g}} \, = \, S_{J, \hat{\g}} \, - \, \frac{\m_0^2}{2} \, S_{J, \hat{\g}}^{\, 2} \, .
	\end{align}
Now the large $\ol{N}$ saddle-point equations of $S_{\eff, \hat{\g}}$ are written as
	\begin{align}
		0 \, &= \, \Big( 1 - \m_0^2 S_{J, \hat{\g}} \Big) \Big( \S_{LR} \, - \, G_{LR}^{q-1} \, - \, \l_\s \, \S_L^\s \S_R^\s  \, + \, \hat{\g} \Big) \, , \\[2pt]
		0 \, &= \, \Big( 1 - \m_0^2 S_{J, \hat{\g}} \Big) \bigg( G_{LR} \, - \, \frac{1}{\S_{LR}} \bigg) \, , \\[2pt]
		0 \, &= \, \Big( 1 - \m_0^2 S_{J, \hat{\g}} \Big) \bigg( \S_a^\s \, - \, (G_a^\s)^{q-1} \bigg) \, , \\
		0 \, &= \, \Big( 1 - \m_0^2 S_{J, \hat{\g}} \Big) \bigg( G_L^\s \, - \, \l_\s \, G_{LR} \S_R^\s \bigg) \, , \\
		0 \, &= \, \Big( 1 - \m_0^2 S_{J, \hat{\g}} \Big) \bigg( G_R^\s \, - \, \l_\s \, G_{LR} \S_L^\s \bigg) \, .
	\end{align}
As in the case with $\hat{\g}=0$, the branch of saddles with $\m_0^2 S_{J, \hat{\g}}=1$ is unphysical. 
Therefore, the saddle-point equations are identical to those discussed in \cite{Goto:2021wfs}.
As in \cite{Goto:2021wfs}, in the limit $\hat{\g} \gg \l_\s \gg 1$, the half-wormhole and wormhole saddles degenerate, and we have a solution
	\begin{align}
		G_{LR} \, \approx \, \hat{\g}^{\frac{1}{q-1}} \, , \qquad \S_{LR} \, \approx \, \hat{\g}^{-\frac{1}{q-1}} \, , \qquad G_a^\s \, , \, \S_a^\s \, \approx \, 0 \, .
	\end{align}

It is useful to distinguish the merger of the wormhole and half-wormhole saddles induced by the explicit Maldacena-Qi interaction from the mechanism discussed in section~\ref{sec:model1}. In the latter case, wormhole-like correlations arise without introducing a direct interaction between the two boundaries. Instead, they originate from averaging the half-wormhole contributions over a common value of $N$. The two mechanisms therefore illustrate different ways in which the distinction between factorized half-wormhole contributions and wormhole-like contributions can become less apparent.

\subsection{Model 2}
In this subsection, we consider the Maldacena-Qi coupling \cite{Maldacena:2018lmt} in the model 2  discussed in section~\ref{sec:model2}.
Let us start from the one-dimensional case. For this model 2, we have $N$ active fermions and $M=N^*-N$ spectator fermions, so we can introduce two types of the Maldacena-Qi coupling:
	\begin{align}
		S_{\textrm{int}} \, &= \, \int d\t \left[ \g_A \sum_{i=1}^N \c_i^L(\t) \c_i^R(\t) + \g_B \sum_{I=N+1}^{N^*} \c_I^L(\t) \c_I^R(\t) \right] \nn\\[4pt]
		&= \, N^* \g_B \, \mathcal{I}\big[G_{LR}^{\tot}\big] \, + \, N \D\g \, \mathcal{I}\big[G_{LR}^{\act}\big] \, ,
	\end{align}
where
	\begin{align}
		\mathcal{I}\big[G_{LR}\big] \, := \, \int d\t \, G_{LR}(\t, \t) \, , \qquad \D\g \, := \, \g_A \, - \, \g_B \, .
	\end{align}
Therefore, the effective action after the partially-disorder averaged is given by
	\begin{align}
		S_{J, \g} \, = \, N^* \Big( S_0 \, + \, \g_B \, \mathcal{I}\big[G_{LR}^{\tot}\big] \Big) \, + \, N \Big( F_{\act} \, + \, \D\g \, \mathcal{I}\big[G_{LR}^{\act}\big] \Big) \, , 
	\end{align}
where $S_0$ is defined by
	\begin{align}
		N^* S_0 \, = \, S_J \, - \, N F_{\act} \, .
	\end{align}
Hence, after the $N$-averaging, we find
	\begin{align}
		S_{\eff, \g} \, = \, S_0 \, + \, \g_B \, \mathcal{I}\big[G_{LR}^{\tot}\big] \, + \, \xi \Big( F_{\act} \, + \, \D\g \, \mathcal{I}\big[G_{LR}^{\act}\big] \Big)
		\, - \, \frac{\xi\m_0^2}{2} \, \Big( F_{\act} \, + \, \D\g \, \mathcal{I}\big[G_{LR}^{\act}\big] \Big)^{\, 2} \, .
	\end{align}

Next let us consider the zero-dimensional case. 
In this case, we rescale the fields by $G_{LR} \to \wtd{J}^{-2/q} G_{LR}$, $\S_{LR} \to \wtd{J}^{2/q} \S_{LR}$, $G^\s \to J_\s^{-1/q} G^\s$ and $\S^\s \to J_\s^{1/q} \S^\s$. 
This introduces rescaled couplings
	\begin{align}
		\hat{\g}_A \, := \, \g_A \, \wtd{J}^{-\frac{2}{q}} \, , \qquad \hat{\g}_B \, := \, \g_B \, \wtd{J}^{-\frac{2}{q}} \, , \qquad \D \hat{\g} \, = \, \hat{\g}_A \, - \, \hat{\g}_B \, .
	\end{align}
Then, the effective action is
	\begin{align}
		S_{\eff, \hat{\g}} \, &= \, - \log\S_{LR}^{\tot} \, + \, \S_{LR}^{\tot} G_{LR}^{\tot} \, - \, \frac{1}{q} (G_{LR}^{\tot} )^q \, + \, \hat{\g}_B G_{LR}^{\tot}\, - \, \frac{2}{q} \log \wtd{J} \nn\\
		&\qquad + \, \x \Big( F_{\act} \, + \, \D\hat{\g} \, G_{LR}^{\act} \Big) \, - \, \frac{\x\m_0^2}{2} \, \Big( F_{\act} \, + \, \D\hat{\g} \, G_{LR}^{\act} \Big)^{\, 2}
	\end{align}
In the standard branch $\x_{\eff} \, = \, \x \big(1-\m_0^2 (F_{\act} +\D\g G_{LR}^{\act}) \big) \ne 0$, the large $\ol{N}$ saddle-point equations are written as
	\begin{gather}
		\S_{LR}^{\tot} \, = \, \big(G_{LR}^{\tot} \big)^{q-1} - \, \hat{\g}_B \, , \qquad
		\big( \S_{LR}^{\tot} \big)^{-1} \, = \, G_{LR}^{\tot} \, + \, \frac{\x_{\eff} \, \S_{LR}^{\act}}{\S_{LR}^{\tot}(\S_{LR}^{\tot} + \S_{LR}^{\act})} \, , \\[2pt]
		\S_{LR}^{\act} \, = \, \l_\s \, \S_L^\s \S_R^\s \, - \, \D\hat{\g} \, , \qquad
		G_{LR}^{\act} \, = \, \frac{1}{\S_{LR}^{\tot} + \S_{LR}^{\act}} \, , \\[4pt]
		\S_a^\s \, = \, (G_a^\s)^{q-1} \, , \qquad
		G_L^\s \, = \, \l_\s \, \S_R^\s G_{LR}^{\act} \, , \qquad
		G_R^\s \, = \, \l_\s \, \S_L^\s G_{LR}^{\act} \, .
	\end{gather}

The first case we consider is the uniform coupling 
	\begin{align}
		\hat{\g}_A \, = \, \hat{\g}_B \, = \, \hat{\g} \, , \qquad \D \hat{\g} \, = \, 0 \, .
	\end{align}
For this in the limit of $\hat{\g} \gg \l_\s$, we find the ordinary saddles found in \cite{Goto:2021wfs}
	\begin{align}
		G_{LR}^{\tot} \, = \, G_{LR}^{\act} \, \approx \, \hat{\g}^{\frac{1}{q-1}} \, , \qquad \S_{LR}^{\tot} \, \approx \, \hat{\g}^{-\frac{1}{q-1}} \, , \qquad
		\S_{LR}^{\act} \, \approx \, 0 \, , \qquad G_a^\s \, , \, \S_a^\s \, \approx \, 0 \, .
	\end{align}

The other case we consider is the active-only coupling 
	\begin{align}
		\hat{\g}_A \, = \, \hat{\g} \, , \qquad  \hat{\g}_B \, = \, 0 \, , \qquad \D \hat{\g} \, = \, \hat{\g} \, .
	\end{align}
In the limit of $\hat{\g} \gg \l_\s$, we have vanishing local sector 
	\begin{align}
		G_a^\s \, , \, \S_a^\s \, \approx \, 0 \, ,
	\end{align}
but 
	\begin{align}
		\S_{LR}^{\act} \, \approx \, - \hat{\g} \, .
	\end{align}
Then the total propagator equation becomes
	\begin{align}
		G_{LR}^{\tot} \, = \, \frac{1-\x_{\eff}}{(G_{LR}^{\tot})^{q-1}} \, + \, \frac{\x_{\eff}}{(G_{LR}^{\tot})^{q-1} - \hat{\g}} \, .
	\end{align}
This equation has a clear interpretation: the first term is the spectator propagator and the second is the active Maldacena-Qi propagator.
Once the total propagator is determined by this equation, the other bi-local fields are determined by
	\begin{align}
		\S_{LR}^{\tot} \, = \, \big(G_{LR}^{\tot} \big)^{q-1} \, , \qquad G_{LR}^{\act} \, = \, \frac{1}{\big(G_{LR}^{\tot} \big)^{q-1} - \hat{\g}} \, . 
	\end{align}

\section{Exact Half-wormhole Solutions}
\label{app:exact}
In this Appendix, we give the exact expression for the half-wormhole saddles discussed in section~\ref{sec:0d-2pt(2)}.
As discussed in section~\ref{sec:0d-2pt(2)}, we assume $\x_{\eff} \ne 0$.
Therefore, the saddle-point equations are given by
	\begin{gather}
		\S_{LR}^{\tot} \, = \, \big(G_{LR}^{\tot} \big)^{q-1} \, , \qquad
		\big( \S_{LR}^{\tot} \big)^{-1} \, = \, G_{LR}^{\tot} \, + \, \frac{\x_{\eff} \, \S_{LR}^{\act}}{\S_{LR}^{\tot}(\S_{LR}^{\tot} + \S_{LR}^{\act})} \, , \label{eq:G_tot-eq-app} \\[2pt]
		\S_{LR}^{\act} \, = \, \l_\s \, \S_L^\s \S_R^\s \, , \qquad
		G_{LR}^{\act} \, = \, \frac{1}{\S_{LR}^{\tot} + \S_{LR}^{\act}} \, , \label{eq:G_act-eq-app} \\[4pt]
		\S_a^\s \, = \, (G_a^\s)^{q-1} \, , \qquad
		G_L^\s \, = \, \l_\s \, \S_R^\s G_{LR}^{\act} \, , \qquad
		G_R^\s \, = \, \l_\s \, \S_L^\s G_{LR}^{\act} \, , \label{eq:G_sigma-eq-app}
	\end{gather}

From the second equation in (\ref{eq:G_tot-eq-app}), we have
	\begin{align}
		\S_{LR}^{\tot} G_{LR}^{\tot} \, = \, D(r) \, ,
	\end{align}
where 
	\begin{align}
		D(r) \, := \, 1 \, - \, \x_{\eff}(r) \frac{r}{1+r} \, , \qquad r \, := \, \frac{\S_{LR}^{\act}}{\S_{LR}^{\tot}} \, .
	\end{align}
Therefore, using the first equation in (\ref{eq:G_tot-eq-app}), we find 
	\begin{align}
		\Big( G_{LR}^{\tot} \Big)^q \, = \, D(r) \, , \qquad \Big( \S_{LR}^{\tot} \Big)^q \, = \, D(r)^{q-1} \, ,
	\end{align}
or
	\begin{align}
		G_{LR}^{\tot} \, = \, D(r)^{\frac{1}{q}} \, e^{\frac{2k\pi i}{q}} \, , \qquad \S_{LR}^{\tot} \, = \, D(r)^{1-\frac{1}{q}} \, e^{-\frac{2k\pi i}{q}} \, ,
	\label{eq:G_tot-sol-app}
	\end{align}
with $k=1, \cdots, q$.
Now, we need to determine $\x_{\eff}(r)$ since this also depends on $r$ via (\ref{eq:xi_eff}).
Since we have
	\begin{align}
		\Big( G^\s_L \Big)^q \, &= \, \S^\s_L \, G^\s_L \, = \, \l_\s \, \S^\s_L \, \S^\s_R \, G^{\act}_{LR} \, = \, \S^{\act}_{LR} \, G^{\act}_{LR} \, , \label{eq:G^sigma_L-relation} \\
		\Big( G^\s_R \Big)^q \, &= \, \S^\s_R \, G^\s_R \, = \, \l_\s \, \S^\s_L \, \S^\s_R \, G^{\act}_{LR} \, = \, \S^{\act}_{LR} \, G^{\act}_{LR} \, , \label{eq:G^sigma_R-relation} 
	\end{align}
we can determine the on-shell value of $F_{\act}$ as
	\begin{align}
		F_{\act}^{\onshell}(r) \, = \, 2 \left( 1 - \frac{1}{q} \right)\frac{r}{1+r} \, - \, \log(1+r) \, .
	\end{align}
Then, $\x_{\eff}(r)$ is given by
	\begin{align}
		\x_{\eff}(r) \, = \, \x \Big( 1 \, - \, \m_0^2 \, F_{\act}^{\onshell}(r) \Big) \, .
	\end{align}
Next, we need to determine $r$. From (\ref{eq:G_act-eq-app}) and (\ref{eq:G_sigma-eq-app}), we have 
	\begin{align}
		\S_{LR}^{\act} \, = \, \l_\s^q \, \Big( \S_{LR}^{\act} \Big)^{q-1} \, \Big( G_{LR}^{\act} \Big)^{2(q-1)} \, .
	\end{align}
Then, the master equation for determining $r$ is obtained as
	\begin{align}
		r^{q-2} \, = \, \l_\s^{-q} (1+r)^{2(q-1)} D(r)^{q-1} \, = \, \l_\s^{-q} (1+r)^{2(q-1)} \left( 1 \, - \, \x_{\eff}(r) \frac{r}{1+r} \right)^{q-1} \, .
	\label{eq:r-mater-eq1}
	\end{align}
By solving this equation for $r$, we can determine the total sector by (\ref{eq:G_tot-sol-app}).
Then, the active sector is also determined as
	\begin{align}
		G_{LR}^{\act} \, &= \, \frac{1}{1+r} \, \Big( \S_{LR}^{\tot} \Big)^{-1} \, = \, \frac{D(r)^{-(1-\frac{1}{q})}}{1+r} \, e^{\frac{2k\pi i}{q}} \, , \\
		\S_{LR}^{\act} \, &= \, r \, \S_{LR}^{\tot} \, = \, r \, D(r)^{1-\frac{1}{q}} \, e^{-\frac{2k\pi i}{q}} \, .
	\end{align}
Finally we determine the local sector. From (\ref{eq:G^sigma_L-relation}) and (\ref{eq:G^sigma_R-relation}), we have
	\begin{align}
		\Big( G^\s_L \Big)^q \, = \, \frac{r}{1+r} \, , \qquad \Big( G^\s_R \Big)^q \, = \, \frac{r}{1+r} \, .
	\end{align}
Then, the local sector is determined as
	\begin{gather}
		G^\s_L \, = \, \left( \frac{r}{1+r} \right)^{\frac{1}{q}} \, e^{\frac{2\ell_L \pi i}{q}} \, , \qquad \S^\s_L \, = \, \left( \frac{r}{1+r} \right)^{1-\frac{1}{q}} \, e^{-\frac{2\ell_L \pi i}{q}} \, , \\
		G^\s_R \, = \, \left( \frac{r}{1+r} \right)^{\frac{1}{q}} \, e^{\frac{2\ell_R \pi i}{q}} \, , \qquad \S^\s_R \, = \, \left( \frac{r}{1+r} \right)^{1-\frac{1}{q}} \, e^{-\frac{2\ell_R \pi i}{q}} \, ,
	\end{gather}
with $\ell_L, \ell_R=1, \cdots, q$.
However, $\ell_L$ and $\ell_R$ are not independent of each other.
To see this we note that the master equation (\ref{eq:r-mater-eq1}) can be written as
	\begin{align}
		\left( \frac{r \, D^{1-\frac{1}{q}}}{\l_\s \, \r^{2(1-\frac{1}{q})}} \right)^q \, = \, 1 \, , \qquad \r \, := \, \frac{r}{1+r} \, .
	\end{align}
Therefore, this also leads to another phase factor $j$ as
	\begin{align}
		r \, D^{1-\frac{1}{q}} \, = \, \l_\s \, \r^{2(1-\frac{1}{q})} \, e^{\frac{2j \pi i}{q}} \, .
	\label{eq:r-mater-eq2}
	\end{align}
On the other hand, from the first equation of (\ref{eq:G_act-eq-app}) we have
	\begin{align}
		r \, D^{1-\frac{1}{q}} \, e^{-\frac{2k \pi i}{q}} \, = \, \l_\s \, \r^{2(1-\frac{1}{q})} \, e^{-\frac{2(\ell_L+\ell_R) \pi i}{q}} \, .
	\end{align}
Hence, comparing these two equations we find
	\begin{align}
		n \, := \, k \, - \, j \, = \, \ell_L+\ell_R \, , \qquad (\textrm{mod}\ \, q)
	\end{align}
Therefore, the local sector is finally written as
	\begin{gather}
		G^\s_L \, = \, \left( \frac{r}{1+r} \right)^{\frac{1}{q}} \, e^{\frac{2\ell_L \pi i}{q}} \, , \qquad \S^\s_L \, = \, \left( \frac{r}{1+r} \right)^{1-\frac{1}{q}} \, e^{-\frac{2\ell_L \pi i}{q}} \, , \\
		G^\s_R \, = \, \left( \frac{r}{1+r} \right)^{\frac{1}{q}} \, e^{\frac{2(n-\ell_L) \pi i}{q}} \, , \qquad \S^\s_R \, = \, \left( \frac{r}{1+r} \right)^{1-\frac{1}{q}} \, e^{-\frac{2(n-\ell_L) \pi i}{q}} \, .
	\end{gather}
Choices of $\ell_L=0$ or $\ell_L=n$ are the solutions given in section~\ref{sec:0d-2pt(2)}.

Let us finally check the $\s \to 0$ limit. This limit corresponds to large $r$ limit, and (\ref{eq:r-mater-eq2}) gives
	\begin{align}
		r \, \approx \, \l_\sigma \, D^{-(1-\frac{1}{q})} \, e^{\frac{2j \pi i}{q}} \, .
	\end{align}
Therefore in this limit, the active sector is given by
	\begin{align}
		G_{LR}^{\act} \, &\approx \, \l_\s^{-1} \, e^{\frac{2(k-j)\pi i}{q}} \, = \, \l_\s^{-1} \, e^{\frac{2n\pi i}{q}} \, , \\
		\S_{LR}^{\act} \, &\approx \, \l_\s \, e^{\frac{2(j-k)\pi i}{q}} \, = \, \l_\s \, e^{-\frac{2n\pi i}{q}} \, .
	\end{align}
These are the approximated solutions used in section~\ref{sec:0d-2pt(2)}.

\bibliographystyle{JHEP}
\bibliography{Refs}

\end{document}